\documentclass[10pt,aps,pre,onecolumn,notitlepage,groupedaddress,
  amsmath,amssymb,longbibliography,showkeys,floatfix]{revtex4-2}

\usepackage{graphicx}
\usepackage{dcolumn}
\usepackage{bm}
\usepackage{hyperref}

\begin{document}


\title{\textbf{Memory Formation and Organization in Adaptive Mechanical Networks} 
}%

\author{Fabrizio Scarpa}
\thanks{ORCID: \url{https://orcid.org/0000-0002-5470-4834}}
\email{f.scarpa@bristol.ac.uk}
\affiliation{Bristol Composites Institute, School of Civil, Aerospace and Design Engineering (CADE), University of Bristol, BS8 1TR Bristol, UK}

\author{Abdulla Alhembar}
\thanks{ORCID: \url{https://orcid.org/0000-0002-5045-9827}.}
\affiliation{Department of Mechanical and Nuclear Engineering, Khalifa University of Science and Technology, Abu Dhabi 127788, United Arab Emirates}
\affiliation{Bristol Composites Institute, School of Civil, Aerospace and Design Engineering (CADE), University of Bristol, BS8 1TR Bristol, UK}

\author{Chrystel D. L. Remillat}
\thanks{ORCID: \url{https://orcid.org/0009-0005-1742-0268}.}
\affiliation{Bristol Composites Institute, School of Civil, Aerospace and Design Engineering (CADE), University of Bristol, BS8 1TR Bristol, UK}

\author{Giuliano Allegri}
\thanks{ORCID: \url{https://orcid.org/0000-0002-0769-8400}.}
\affiliation{Bristol Composites Institute, School of Civil, Aerospace and Design Engineering (CADE), University of Bristol, BS8 1TR Bristol, UK}

\author{Charles de Kergariou}
\thanks{ORCID: \url{https://orcid.org/0000-0003-3893-4047}.}
\affiliation{Bristol Composites Institute, School of Civil, Aerospace and Design Engineering (CADE), University of Bristol, BS8 1TR Bristol, UK}

\author{Ludovico Cademartiri}
\thanks{ORCID: \url{https://orcid.org/0000-0001-8805-9434}.}
\affiliation{Department of Chemistry, Life Sciences, and Environmental Sustainability, University of Parma, Parco Area delle Scienze 11/a, 43124, Parma, Italy}

\author{Adam W. Perriman}
\thanks{ORCID: \url{https://orcid.org/0000-0003-2205-9364}.}
\affiliation{School of Biochemistry and Biomedical Sciences, University of Bristol, BS8 1TD Bristol, UK}
\affiliation{Research School of Chemistry and John Curtin School of Medical Research, Australian National University, Canberra, ACT 2601, Australia}

\date{December 10, 2026}

\begin{abstract}
We investigate adaptive mechanical networks composed of nonlinear mechanical neurons coupled through memristive synapses with internal memory variables. Learning emerges from the competition between activity-dependent reinforcement and forgetting, which modifies the effective synaptic connectivity through a multistable memory landscape. Numerical simulations demonstrate memory formation and reconstruction in networks of Duffing, bistable and snap-through neurons. The learned states are characterized through overlap matrices, memory distances and principal-component representations, revealing the formation of structured memory manifolds. Finite-size analyses show that increasing the network size produces progressively larger geometric separation between memories while preserving high memory overlap and near-unity recall performance. Additional robustness studies indicate that the principal observables depend only weakly on variations in network density, neuron potential and forcing protocol. Together, the results suggest that adaptive synaptic dynamics organize memories into increasingly extensive yet strongly correlated manifolds, providing a mechanical framework for studying memory formation, memory robustness and memory organization in adaptive dynamical systems. 
\end{abstract}
\maketitle
\enlargethispage{-2\baselineskip}


\section{Introduction}
Most engineering structures are designed to respond reproducibly to external loading. A spring returns to the same configuration after each loading cycle, a beam vibrates according to fixed material properties, and a network of coupled oscillators evolves according to dynamics determined by its constitutive parameters. In such systems, previous mechanical experiences do not generally modify future behaviour. Biological systems operate differently. Repeated stimulation can modify the strength of internal connections through activity-dependent synaptic plasticity, allowing information about past experiences to influence future responses and providing the foundation for learning and memory \cite{Hebb1949,Tyssowski2023}. This ability to learn, adapt and retain memories is commonly associated with neural systems, where information is encoded through changes in synaptic connectivity. 

An intriguing question therefore arises: can entirely mechanical systems exhibit analogous behaviour? The discovery of memristive systems established that constitutive properties can depend on internal memory variables and loading history \cite{Chua1971,ChuaKang1976}. Mechanical analogues of memristive systems were subsequently introduced by Pei and co-workers, demonstrating that force transmission, dissipation and hysteresis can depend explicitly on internal mechanical memory states \cite{Pei2015}. These developments revealed that memory can emerge as a genuine physical property of mechanical systems, rather than as an abstract computational construct.

More recently, memory and learning have increasingly been explored at the level of adaptive mechanical systems. Stern \emph{et al.} demonstrated that nonlinear elastic networks can continually acquire multiple memories through adaptive mechanical interactions, highlighting the role of nonlinearity in mitigating memory overwriting \cite{Stern2020}. At smaller scales, viscoelastic nanomechanical devices have been shown to reproduce neuron-like dynamics, memory retention and neuromorphic functionalities through intrinsic physical mechanisms, illustrating the possibility of in-material computing without conventional electronic architectures \cite{Satterthwaite2026}. Pneumatic memristors based on elastic multistability have further demonstrated that memory and computation can be integrated within individual mechanical elements, providing a route toward mechanical intelligence and non-von Neumann information processing \cite{Zhao2026}. In parallel, neuromorphic metamaterials and multistable origami architectures have demonstrated mechanosensing, associative learning and memory-enabled computation using hybrid electromechanical elements and multistable origami, respectively \cite{Riley2022,Liu2023}. Collectively, these studies indicate that memory, adaptation and information processing can emerge as physical properties of mechanical systems.

The existence of memory alone, however, does not explain how memories are organized, retrieved or maintained. A complementary perspective originates from attractor-based neural networks, in which memories correspond to stable states embedded within a high-dimensional dynamical landscape \cite{Hopfield1982}. Subsequent statistical-mechanical formulations connected memory retrieval, interference and stability to the geometry of energy landscapes and attractor basins \cite{Amit1985}. These developments suggest a natural question: can mechanical memory systems be organized into adaptive networks in which memories emerge as dynamical attractors rather than merely as local material states?

Despite substantial progress in memristive mechanics, mechanical
learning and adaptive materials, the relationship between adaptive memory, learning and forgetting dynamics, attractor formation and network-level memory organization remains relatively unexplored. Existing approaches generally focus on memory-enabled devices, mechanical implementations of learning architectures or the continual adaptation of prescribed configurations. Comparatively less attention has been devoted to understanding how memories are formed, organized and retrieved in adaptive mechanical networks whose connectivity evolves through internal memory states.

The present work contributes toward this direction by introducing a class of \emph{learning mechanical networks} composed of nonlinear mechanical units coupled through adaptive memristive synaptic oscillators. Each synapse possesses an internal memory variable that evolves through the competition between activity-dependent reinforcement, which promotes memory formation through sustained synaptic motion, and forgetting, which continuously drives the memory field toward its untrained state. Learning therefore emerges from the physical dynamics of the system itself rather than from an externally imposed optimization procedure. Memories are represented by physical states of the adaptive network rather than by digitally stored parameters.

A central ingredient of the formulation is a multistable memory
landscape that allows the adaptive synapses to occupy multiple
preferred memory states corresponding to different levels of
training. Repeated stimulation modifies the memory field, which in turn alters the effective connectivity of the network. The
resulting feedback between activity, memory and connectivity gives rise to learned memory states, memory reconstruction and consolidation. Unlike previous device-level approaches, the present framework also permits the investigation of memory organization at the network scale through overlap geometry, attractor structure and memory-manifold representations.

An important outcome of the nondimensional formulation is the emergence of a learning number \(\mathcal R=H/\Lambda\), which quantifies the competition between memory generation and forgetting. The framework is intentionally formulated in a general form. The nonlinear mechanical units are represented by an arbitrary potential \(U(\mathbf u)\), allowing the same theory to describe Duffing oscillators, bistable elements, snap-through structures and multistable metamaterial unit cells. Consequently, the phenomena reported here do not depend upon a specific mechanical realization but instead emerge from the interaction of nonlinear dynamics, adaptive memory evolution and network connectivity.

The principal contributions of this work are fivefold. First, a general dimensionless theory of adaptive mechanical learning networks is formulated. Second, adaptive memristive synapses governed by a multistable memory landscape are introduced. Third, the model demonstrates memory formation, associative recall and finite attraction basins in an entirely mechanical setting. Fourth, the influence of reinforcement and forgetting is quantified through the learning number \(\mathcal R\). Finally, the learned states are characterized through overlap matrices, memory distances and principal-component representations, revealing the emergence of structured memory manifolds and finite-size memory organization. Together, these results provide a framework for investigating learning, memory formation and attractor organization in adaptive mechanical systems, and suggest possible connections with broader concepts such as learning matter and mechanical intelligence.
\section{Learning Mechanical Network Model}

\subsection{Physical architecture and dimensional governing equations}

\begin{figure}
    \centering
    \includegraphics[width=1\linewidth]{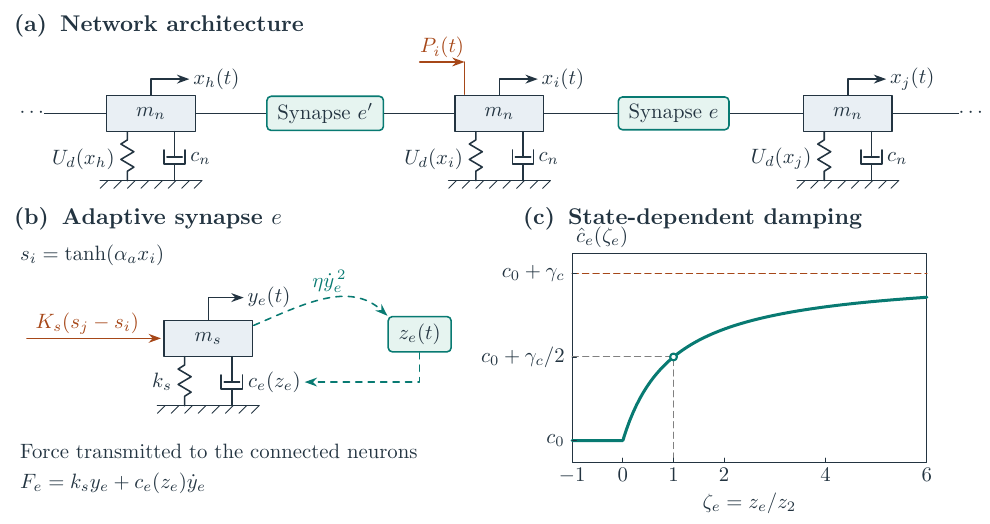}
    \caption{Learning mechanical network with adaptive memristive synapses.
(a) Network architecture consisting of nonlinear mechanical neurons
\(m_n\) with generalized coordinates \(x_i(t)\), local nonlinear
potentials \(U_d(x_i)\), damping \(c_n\), and external excitation
\(P_i(t)\). Neurons are coupled through adaptive synapses that
mediate information transfer across the network.
(b) Expanded representation of synapse \(e\), comprising a synaptic
oscillator \((m_s,k_s,c_e)\), internal coordinate \(y_e(t)\), and
memory state \(z_e(t)\). Activity differences drive the oscillator [Eqs.~\eqref{eq:dimSynapse} and~\eqref{eq:activation}]. Its transmitted force and memory evolution follow Eqs.~\eqref{eq:synforce} and~\eqref{eq:memory}, respectively.
(c) Bounded adaptive damping law for the dimensionless state \(\zeta=z_e/z_2\)
showing the memory-dependent constitutive response of the adaptive
synapse. The damping coefficient remains positive and bounded,
varying between the dimensionless limits \(c_0\) and \(c_0+\gamma_c\). Through this coupling
between activity, memory and dissipation, the network acquires the
ability to modify its future dynamics based on its previous
stimulation history.}
\label{fig:Figure_1_scheme}
\end{figure}

The proposed system consists of a network of nonlinear mechanical units coupled through adaptive memristive synapses.
The network is represented as an undirected graph containing \(N\) neurons and \(E\) synaptic connections (Figure \ref{fig:Figure_1_scheme}). Each neuron possesses a generalized displacement coordinate $x_i(t),
\qquad i=1,\ldots,N$, while each synapse is described through an internal coordinate $y_e(t), \qquad e=1,\ldots,E$ and a memory variable $z_e(t)$. The neurons generate the primary network dynamics, the synaptic oscillators mediate interactions between neighbouring units and the memory variables govern adaptation of the synaptic constitutive response. Learning therefore emerges from the coupled evolution of neurons, synapses and memory states. Unless otherwise stated, the results presented in the main text correspond to a reference network containing $N=80$ neurons generated using an Erd\H{o}s--R\'enyi graph with connection probability $p_{\rm edge}=0.05$. This choice produces a sparse adaptive network while remaining computationally tractable. The influence of network size, graph density and neuron potential is examined in Figs.~\ref{fig:finistesizescaling}--\ref{fig:associativerecall} and Appendix~\ref{app:geometry}. Appendix~\ref{app:numerics} gives the numerical protocol.

\subsection{Governing Equations}
The dimensional neuron dynamics are:

\begin{equation}
    m_n\ddot x_i + c_n\dot x_i + \frac{\partial U_d}{\partial x_i} = \sum_{e=1}^{E} B_{ie}F_e + P_i(t)
\label{eq:dimNeuron}
\end{equation}

where \(m_n\) and \(c_n\) are the neuron mass and damping, \(U_d\) is the neuron potential, \(B_{ie}\) is the incidence matrix and \(F_e\) is the force transmitted through synapse \(e\).

The nonlinear mechanical response of each neuron is determined by the potential \(U_d(x)\). To demonstrate that the learning behaviour is not specific to a particular local dynamics, three representative classes of mechanical neuron are considered. For a Duffing neuron:

\begin{equation}
    U_d(x) = \frac{k_n}{2}x^{2} + \frac{\alpha}{4}x^{4}
    \label{eq:DuffingPotential}
\end{equation}

which corresponds to a single-well nonlinear oscillator. For a bistable neuron:

\begin{equation}
U_d(x) = -\frac{k_n}{2}x^{2} + \frac{\alpha}{4}x^{4}
\label{eq:BistablePotential}
\end{equation}

which possesses two energetically equivalent stable configurations. For a snap-through neuron:

\begin{equation}
U_d(x) = \frac{\alpha}{4}x^{4} - \frac{\beta}{3}x^{3} + \frac{k_{\rm sn}}{2}x^{2}
\label{eq:SnapPotential}
\end{equation}

where \(k_{\rm sn}\) is the quadratic potential coefficient. This potential generates an asymmetric multistable energy landscape characteristic of snap-through mechanical systems. The corresponding restoring forces are obtained from:

\begin{equation}
f_n(x) = - \frac{\partial U_d}{\partial x}
\end{equation}

These three neuron models span a broad range of nonlinear mechanical behaviours, ranging from weakly nonlinear oscillations to multistable and snap-through responses. Comparing their resulting memory manifolds therefore provides a useful assessment of the extent to which the observed learning phenomena depend on the local neuron dynamics.

The synaptic dynamics are governed by:
\begin{equation}
    m_s\ddot y_e + c_e(z_e)\dot y_e + k_sy_e = K_s (s_j-s_i)
\label{eq:dimSynapse}
\end{equation}

where neuron activity is represented by:
\begin{equation}
    s_i = \tanh(\alpha_a x_i). 
    \label{eq:activation}
\end{equation}

The force transmitted through the synapse is:
\begin{equation}
    F_e = k_sy_e + c_e(z_e)\dot y_e 
    \label{eq:synforce}
\end{equation}

\subsection{Adaptive Memristive Synapses}
The adaptive synapses provide the mechanism through which learning is introduced into the network. Inspired by mechanical analogues of memristive systems \cite{Chua1971,ChuaKang1976,Pei2015}, the synaptic damping coefficient is assumed to depend on an internal memory state:

\begin{equation}
    c_e(z_e) = c_{0,d} + \gamma_{c,d} \frac{\max(z_e,0)}{z_2+\max(z_e,0)}
    \label{eq:ce}
\end{equation}

The dimensional coefficients \(c_{0,d}>0\) and \(\gamma_{c,d}\geq0\) set the baseline damping and its maximum increase. Consistent with the dimensionless law in Eq.~\eqref{eq:nd-damping}, we use \(z_2>0\) as the half-saturation memory scale. Equation~(\ref{eq:ce}) is monotonic and bounded, $ c_{0,d} \le c_e \le c_{0,d}+\gamma_{c,d}$, ensuring positive dissipation and finite adaptive coupling.

The memory evolution law is constructed from three physically motivated contributions: a gradient-flow relaxation toward minima of a multistable memory landscape, a forgetting mechanism producing finite memory lifetime, and an activity-dependent reinforcement term. Gradient-flow dynamics are widely used to describe relaxation toward attractors in nonlinear dynamical systems \cite{Strogatz2018,Wiggins2003}. Here the linear forgetting term sets the decay timescale. The reinforcement term is motivated by the activity-dependent evolution of internal state variables in memristive systems and their mechanical analogues \cite{Chua1971,ChuaKang1976,Pei2015}. The resulting memory dynamics are written as:

\begin{equation}
    \dot z_e = - A \frac{\partial \Phi_d}{\partial z_e} - \lambda z_e + \eta \dot y_e^2
    \label{eq:memory}
\end{equation}

where the first term drives relaxation toward preferred memory states, the second term produces forgetting and the third term provides activity-dependent reinforcement. The adaptive synapse therefore simultaneously transmits information, dissipates energy, stores memory and modifies future network connectivity.

\subsection{Memory Landscape and Boundary Conditions}\label{sec:dim-landscape}
To represent memory storage and consolidation, the memory field is assumed to evolve within a multistable landscape. The use of multiple energy minima as memory states is consistent with attractor-based descriptions of memory \cite{Hopfield1982,Amit1985} and with the role of multistability in nonlinear dynamical systems \cite{Wiggins2003}. From a mechanical perspective, such landscapes are analogous to the multiple stable configurations observed in bistable and reprogrammable mechanical metamaterials \cite{Bilal2017}. Accordingly, the memory storage and relaxation toward preferred memory states in Eq.~\eqref{eq:memory} are governed by the multistable dimensional potential:

\begin{equation}
\Phi_d(z) = z^2 (z-z_1)^2 (z-z_2)^2
\label{eq:memorypotential}
\end{equation}

whose minima at $z=0, \ z=z_1,\ z=z_2$ may be interpreted as preferred memory levels of the underlying landscape. Their effective stability depends on the balance between reinforcement and forgetting introduced in Eq.~(\ref{eq:memory}) and discussed further in Appendix~\ref{app:effectivelandscape}.

The network is treated as a free adaptive graph. No displacement, velocity or memory constraints are imposed on any node or edge. The graph topology is generated according to the Erd\H{o}s--R\'enyi construction \cite{Erdos1959,Gilbert1959}, in which every potential edge is introduced independently with probability \(p_{\rm edge}\). The resulting adjacency matrix is subsequently symmetrized before construction of the incidence matrix \(\mathbf B\). Learning is introduced through localized excitations:

\begin{equation}
P_i(t) = \begin{cases} 
        P_0\sin(\omega t), & i\in\mathcal P, \\ 0, & i\notin\mathcal P
        \end{cases}
\end{equation}

where \(\mathcal P\) denotes the set of stimulated neurons. All simulations are initialized from an untrained state with vanishing synaptic and memory variables.

\subsection{Dimensionless Formulation} 
To identify the dominant physical mechanisms and reduce the number of independent parameters, the governing equations are rewritten in dimensionless form. Introducing:
\begin{equation}
\tau = \omega_n t, \qquad \omega_n = \sqrt{\frac{k_n}{m_n}}\label{eq:time-scale}
\end{equation}

together with normalized coordinates:
\begin{equation}
u_i = \frac{x_i}{x_c}, \qquad v_e = \frac{y_e}{x_c}, \qquad \zeta_e = \frac{z_e}{z_2}\label{eq:coordinate-scales}
\end{equation}

A characteristic force scale is chosen as:

\begin{equation}
    F_c = k_n x_c.\label{eq:force-scale}
\end{equation}

Dividing each applied force by \(F_c\) gives \(p_i=P_i/F_c\).

Primes denote differentiation with respect to \(\tau\), and dots denote differentiation with respect to \(t\). The normalized quantities yield the dimensionless system:

\begin{equation}
\mathbf u'' + 2\zeta_N\mathbf u' + \nabla U(\mathbf u) = \mathbf B \mathbf f_s + \mathbf p(\tau)
\label{eq:nond_mech_net}
\end{equation}

where:

\begin{equation}
p_i(\tau) = \begin{cases} \Pi_p \sin(\Omega\tau), & i\in\mathcal P, \\ 0, & i\notin\mathcal P
\end{cases}
\label{eq:ndForcing}
\end{equation}

Here \(\Pi_p=P_0/F_c\) and \(\Omega=\omega/\omega_n\).

The other equations of the dimensionless system are:

\begin{equation}
\mu_s\mathbf v'' + \widehat{\mathbf c}(\boldsymbol\zeta) \circ \mathbf v' + \kappa_s\mathbf v = \Gamma\mathbf g(\mathbf u)
\label{eq:nond_memory_net}
\end{equation}

\begin{equation}
\boldsymbol\zeta' = - \Pi\nabla_{\boldsymbol\zeta}\Phi_{\Sigma} - \Lambda\boldsymbol\zeta + H(\mathbf v' \circ \mathbf v')
\label{eq:nond_memory_leaning}
\end{equation}

Here \(\circ\) denotes componentwise multiplication. For an edge \(e=(i,j)\),
\(g_e=\tanh(a u_j)-\tanh(a u_i)\), with \(a=\alpha_a x_c\), and
\(f_{s,e}=F_e/F_c=\kappa_s v_e+\hat c_e(\zeta_e)v'_e\), where
\begin{equation}
 \hat c_e(\zeta_e)=c_0+\gamma_c\frac{\zeta_e^+}{1+\zeta_e^+},\qquad
 \zeta_e^+=\max(\zeta_e,0).
 \label{eq:nd-damping}
\end{equation}
The dimensionless coefficients \(c_0\) and \(\gamma_c\) are obtained by dividing their dimensional counterparts by \(m_n\omega_n\).
The network potentials \(U\) and \(\Phi_\Sigma\) sum the respective neuron and synapse contributions [Eqs.~\eqref{app:eq_Unond} and~\eqref{eq:globalMemoryPotential}]. Appendix~\ref{app:nondim} gives the derivation.

The principal dimensionless groups are summarized in Table~\ref{tab:nondimgroups}. Of particular importance is the learning number:
\begin{equation}
    \mathcal R = \frac{H}{\Lambda}
    \label{eq:R}
\end{equation}

which quantifies the competition between activity-driven memory generation and forgetting and emerges as the principal control parameter governing memory formation.

\begin{table}[t]
\caption{Dimensionless control parameters governing the learning
mechanical network.}
\label{tab:nondimgroups}
\begin{ruledtabular}
\begin{tabular}{lll}
Symbol & Definition & Interpretation \\
\hline

$\zeta_N$
&
$\dfrac{c_n}{2\sqrt{k_n m_n}}$
&
Neuron damping ratio
\\[2mm]

$\mu_s$
&
$\dfrac{m_s}{m_n}$
&
Synaptic inertia ratio
\\[2mm]

$\kappa_s$
&
$\dfrac{k_s}{k_n}$
&
Relative synaptic stiffness
\\[2mm]

$\Gamma$
&
$\dfrac{K_s}{k_n x_c}$
&
Neuron--synapse coupling
\\[2mm]

$\Pi$
&
$\dfrac{A z_2^4}{\omega_n}$
&
Memory-landscape strength
\\[2mm]

$\Lambda$
&
$\dfrac{\lambda}{\omega_n}$
&
Dimensionless forgetting rate
\\[2mm]

$H$
&
$\frac{\eta\omega_n x_c^2}{z_2}$
&
Learning strength
\\[2mm]

$\rho_1$
&
$\dfrac{z_1}{z_2}$
&
Relative position of intermediate memory state
\\[2mm]

$\Pi_p$
&
$\dfrac{P_0}{k_n x_c}$
&
Dimensionless forcing amplitude
\\[2mm]

$\Omega$
&
$\dfrac{\omega}{\omega_n}$
&
Dimensionless forcing frequency
\\[2mm]

$\mathcal R$
&
$\dfrac{H}{\Lambda}$
&
Learning number
\\

\end{tabular}
\end{ruledtabular}
\end{table}

\section{Adaptive Learning and Energetic Interpretation}
The adaptive evolution of the memory field is governed by the dimensionless parameters \(\Pi\), \(\Lambda\) and \(H\) in Table~\ref{tab:nondimgroups}, which respectively control the landscape relaxation, forgetting and activity-driven reinforcement. The competition between these mechanisms is responsible for the emergence of learned states and adaptive connectivity. The effective coupling evolves with the memory field, so the future response depends upon the loading history.
\subsection{Activity-Driven Learning}\label{sec:activity_driven_learning} 
The memory equation~\eqref{eq:nond_memory_leaning} combines landscape relaxation, forgetting and activity-driven reinforcement. For each synapse, the first term, \(-\Pi\Phi'(\zeta_e)\), represents relaxation toward minima of the bare memory landscape and follows the standard gradient-flow construction \cite{Strogatz2018,Wiggins2003}. The second term, \(-\Lambda\zeta_e\), represents forgetting and continuously removes memory from the system.

In the absence of reinforcement, the memory dynamics reduce to:

\begin{equation}
    \zeta_e' = - \Pi \Phi'(\zeta_e) - \Lambda\zeta_e.\label{eq:forgettingDynamics}
\end{equation}

The resulting dynamics may be interpreted as a gradient flow within the effective memory landscape:

\begin{equation} \Phi_{\rm eff}(\zeta) = \Pi\Phi(\zeta) + \frac{\Lambda}{2}\zeta^2. \label{eq:effectiveMemoryLandscape}
\end{equation}

The forgetting term therefore modifies the original multistable landscape by favouring the untrained state \(\zeta=0\). The stability of non-zero memory levels consequently depends on the balance between reinforcement and forgetting.

In the absence of reinforcement, the memory state therefore relaxes toward lower-memory configurations. The linear term sets a forgetting timescale \(1/\Lambda\). The final contribution $H(v'_e)^2$ is responsible for learning. This reinforcement term is motivated by the activity-dependent evolution of internal state variables in memristive systems \cite{Chua1971,ChuaKang1976,Pei2015}. Unlike classical memristive constitutive models, the present formulation assumes memory growth proportional to the squared synaptic velocity, thereby linking learning directly to the local mechanical activity of the synapse. Because the synaptic velocity appears quadratically, reinforcement is always non-negative and increases with mechanical activity. Consequently, frequently activated synapses accumulate memory more rapidly than inactive ones. Learning therefore emerges directly from mechanical dynamics rather than from externally prescribed optimization procedures.

\subsection{Multistable Memory Landscape}
The memory dynamics are organized by the multistable potential:

\begin{equation}
    \Phi(\zeta) = \zeta^2 (\zeta-\rho_1)^2 (\zeta-1)^2 
    \label{eq:memoryLandscape}
\end{equation}

which is introduced as a simple phenomenological model with three minima in the bare potential. The use of multistable energy landscapes to represent memory is consistent with attractor-based descriptions of neural memory \cite{Hopfield1982,Amit1985} and with the role of metastable wells in nonlinear dynamical systems \cite{Wiggins2003}. From a mechanical perspective, the multiple minima may be interpreted as distinct dynamically maintained configurations analogous to the stable states observed in multistable mechanical metamaterials \cite{Bilal2017}. This potential possesses three minima located at \(\zeta=0\), \(\zeta=\rho_1\) and \(\zeta=1\), which define preferred memory levels of the underlying landscape. The effective stability of these states depends on the balance between reinforcement and forgetting discussed in Sec.~\ref{sec:activity_driven_learning} and Appendix~\ref{app:effectivelandscape}.  The barriers of the bare potential contribute to the relaxation term in Eq.~\eqref{eq:forgettingDynamics}. Memory formation may therefore be viewed as the progressive migration of the synaptic state through a multistable landscape under the action of repeated mechanical stimulation.

\subsection{Learning Number}
Equation~\eqref{eq:nond_memory_leaning} reveals that learning depends on the competition between reinforcement and forgetting. The learning number defined in Eq.~\eqref{eq:R} compares their coefficients. The parameter \(H\) controls the rate at which synaptic activity generates memory, whereas \(\Lambda\) controls the rate at which memory decays. For $\mathcal R \ll 1$, forgetting dominates and memory remains weak. For $\mathcal R \gg 1$, activity-driven reinforcement dominates, leading to learned memory states. As shown later, \(\mathcal R\) acts as the principal control parameter governing memory accumulation and memory robustness.

\subsection{Effective Mechanical-Memory Energy}
Although the adaptive network is not a conservative system, it is useful to introduce an effective energy-like functional:

\begin{equation}
    \mathcal E = E_m + \Pi\Phi_{\Sigma}(\boldsymbol\zeta)
    \label{eq:effectiveEnergy}
\end{equation}

with:

\begin{equation}
    \Phi_{\Sigma}(\boldsymbol{\zeta}) = \sum_{e=1}^{E} \Phi(\zeta_e). \label{eq:globalMemoryPotential}
\end{equation}

The dimensional mechanical energy is normalized by the characteristic energy scale $E_c = k_n x_c^2$, giving

\begin{equation}
    E_m = \frac12 (\mathbf u')^{T}\mathbf u' + U(\mathbf u) + \frac{\mu_s}{2} (\mathbf v')^{T}\mathbf v' + \frac{\kappa_s}{2} \mathbf v^{T} \mathbf v.
\end{equation}

The term $E_m$ in Eq.~\eqref{eq:effectiveEnergy} is the dimensionless mechanical energy. The quantity $\mathcal{E}$ should be interpreted as an effective mechanical--memory energy. Although it provides a useful energetic description of the adaptive dynamics, it is not generally a strict Lyapunov functional because activity-dependent reinforcement continuously injects memory into the system. The minima of \(\Phi\) define preferred memory states, while the mechanical dynamics determine how trajectories move between those states.

\subsection{Emergence of Learned Network Connectivity} 
A key consequence of the adaptive dynamics is that memory modifies the effective network connectivity through the damping law in Eq.~\eqref{eq:nd-damping}.

The adaptive damping coefficient effectively acts as a synaptic weight. Increasing memory modifies the amplitude and phase of the
frequency-dependent synaptic response, thereby altering future
force transmission through the network. The learned network connectivity therefore emerges from the accumulated history of mechanical activity. Changes in the memory variable therefore alter the synaptic force transmitted between neurons and consequently modify future network dynamics. A feedback loop is thus established:

\begin{equation} \text{activity} \rightarrow \text{memory} \rightarrow \text{connectivity} \rightarrow \text{activity}. \end{equation}

Unlike conventional mechanical systems, whose response is governed entirely by their instantaneous state and constitutive parameters, the adaptive network develops an internal memory structure that continuously modifies its future evolution. The memory field therefore acts as an evolving internal architecture through which previous mechanical activity influences future force transmission. In this sense, the network may be interpreted as a form of learning matter: a material system whose response depends not only on its current configuration but also on the history encoded in its internal memory variables. Through repeated stimulation, the feedback process generates learned memory configurations that subsequently act as memory attractors. The network therefore evolves from a passive collection of coupled oscillators into an adaptive dynamical system capable of memory formation, recall similarity and learning-like behaviour.

\section{Memory Formation and Organization}
The adaptive learning mechanism introduced in the previous section generates a family of learned states through the evolution of the synaptic memory field. This section examines the emergence, organization and finite-size structure of these memories. Unless otherwise stated, all results correspond to the reference network (\(N=80\), \(p_{\rm edge}=0.05\), $\Pi_p=2$ and $\Omega=1.1$). 
\subsection{Memory Formation}
\begin{figure}[!htbp]
    \centering
    \includegraphics[width=1\linewidth]{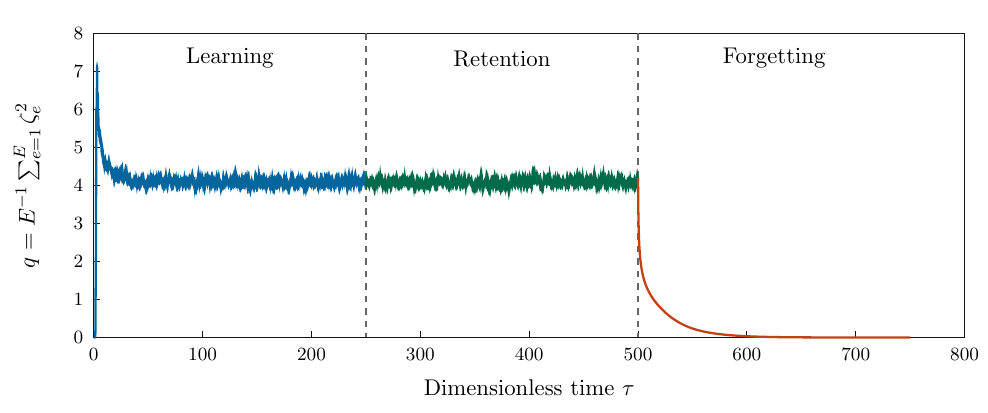}
    \caption{Evolution of the memory order parameter \(q\) [Eq.~\eqref{eq:q}] during learning, retention and forgetting. During training, synaptic activity increases the memory content of the network and drives the system toward a learned state. When external stimulation is removed, the memory remains approximately constant, indicating retention of the learned configuration. Setting the learning strength to zero removes reinforcement, allowing a gradual decay of the memory field toward lower-memory states. The figure illustrates the coexistence of memory formation, consolidation and forgetting within the adaptive mechanical network.}
    \label{fig:learnretainforget}
\end{figure}

To quantify memory accumulation during training, we introduce the global memory order parameter:

\begin{equation}
    q = \frac{1}{E} \sum_{e=1}^{E} \zeta_e^2
    \label{eq:q}
\end{equation}
The quantity \(q\) measures the overall magnitude of memory stored within the adaptive network. Figure~\ref{fig:learnretainforget} shows the evolution of \(q\) during learning, retention and forgetting. Starting from \(q=0\), the memory content initially overshoots to about 7 and then fluctuates near 4 during training. Synaptic motion supplies reinforcement through Eq.~\eqref{eq:nond_memory_leaning}. Subsequent removal of the external excitation produces a retention phase, while suppression of reinforcement causes the memory content to decay. The figure therefore demonstrates that the proposed framework captures the three essential components of learning dynamics: memory acquisition, memory retention and forgetting. During retention, the mean-square memory stays near its late-training value. Conversely, removal of reinforcement leaves landscape relaxation and forgetting to drive a gradual return toward low-memory configurations. The forgetting phase converges toward the untrained state, reflecting the dominant role of the forgetting term in the effective memory landscape under the baseline parameter set.  The figure therefore demonstrates that memory storage is a dynamic balance between reinforcement, stabilization and decay.

\subsection{Learned Memory States}
Training with different excitation patterns produces a collection of learned memory configurations:

\begin{equation}
\mathcal M = \{ \boldsymbol{\zeta}^{(1)}, \boldsymbol{\zeta}^{(2)}, \dots, \boldsymbol{\zeta}^{(M)} \}
\end{equation}

The similarity between memory states is quantified through the overlap matrix:
\begin{equation}
    Q_{ij} = \frac{ \boldsymbol{\zeta}^{(i)} \cdot \boldsymbol{\zeta}^{(j)} } { \| \boldsymbol{\zeta}^{(i)} \| \, \| \boldsymbol{\zeta}^{(j)} \| }
    \label{eq:overlap}
\end{equation}

Because overlap alone does not uniquely determine geometric separation, we additionally compute the Euclidean distance matrix:

\begin{equation}
D_{ij} = \left\| \boldsymbol{\zeta}^{(i)} - \boldsymbol{\zeta}^{(j)} \right\|
\label{eq:distance}
\end{equation}

\begin{figure}[!htbp]
    \centering
    \includegraphics[width=1\linewidth]{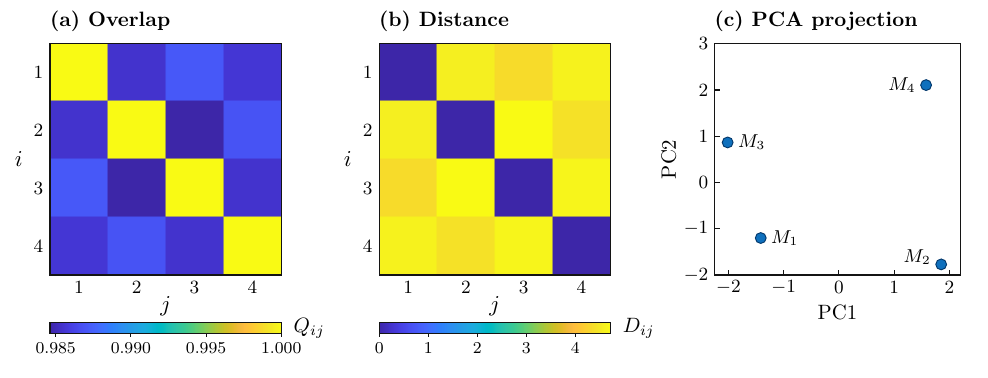}
    \caption{Geometry of the trained memory states in the adaptive mechanical network. (a) Pairwise overlap matrix \(Q_{ij}\) between learned memories. (b) Euclidean distance matrix \(D_{ij}\) computed from the memory states. (c) Principal-component projection of the memory manifold. Each point represents one of the four trained memory vectors. The pairwise overlaps quantify the similarity in their directions.}
    \label{fig:memorygeometryr}
\end{figure}

Together, \(Q_{ij}\) and \(D_{ij}\) characterize the geometry of memory space. Figure~\ref{fig:memorygeometryr} presents representative overlap matrices, distance matrices and principal-component projections of the learned memory states. Despite their high pairwise overlaps, the four learned memories occupy distinct points in the principal-component projection. The learned memories therefore remain strongly correlated while occupying distinct regions of memory space. This behaviour indicates that the adaptive network may develop a shared memory structure upon which memory-specific structures are superimposed.

\subsection{Principal-Component Representation}
To visualize the organization of memory space, principal-component analysis (PCA) is applied to the collection of learned memory vectors \cite{Jolliffe2002}. Let $\mathbf a_i = (a_{i1},a_{i2})$ denote the coordinates of memory \(i\) in the reduced PCA space. The resulting memory manifold provides a low-dimensional representation of the dominant directions of variation among the stored memories. The PCA landscapes reveal that the geometric extent of the memory manifold increases systematically with network size (Figs.~\ref{fig:memorymanifold} and~\ref{fig:app_PCA_snap}--\ref{fig:app_PCA_bistable}). As the number of neurons increases, the memories occupy progressively larger regions of the reduced-order space, indicating increasing geometric separation between learned states.

\subsection{Finite-Size Scaling}
\begin{figure}[!htbp]
    \centering
    \includegraphics[width=1\linewidth]{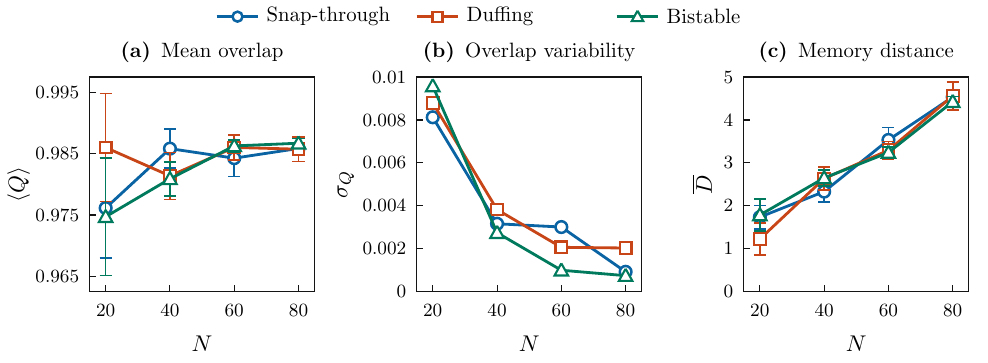}
    \caption{Finite-size evolution of memory geometry for snap-through, Duffing and bistable neuron potentials. (a) Mean pairwise overlap \(\langle Q\rangle\), computed excluding the diagonal elements of the overlap matrices. Error bars indicate one standard deviation of the off-diagonal overlap values. (b) Overlap variability \(\sigma_Q\). (c) Mean pairwise memory distance \(\overline D\), with one-standard-deviation error bars. For all three neuron models, the mean overlap remains high while the overlap variability decreases and the mean memory distance increases with network size. These results indicate that larger networks develop progressively more differentiated memory manifolds while consistent with the presence of a shared memory structure.}
    \label{fig:finistesizescaling}
\end{figure}

To evaluate the robustness of the learned memory structures, simulations were repeated for networks ranging from $N=20$ to $N=80$ and for graph densities $p_{\rm edge} = 0.05,\;0.10,\;0.20$. The results indicate that the principal observables are affected more strongly by network size than by graph density. Figure~\ref{fig:finistesizescaling} summarizes the resulting finite-size behaviour through three quantities: the mean memory overlap $\langle Q\rangle$, the overlap variability $\sigma_Q$ and the mean pairwise memory distance $\overline D$. The mean overlap remains approximately constant over the investigated size range, suggesting the existence of a shared memory structure. At the same time, the overlap variability decreases and the mean memory distance increases. The adaptive network therefore develops increasingly differentiated memory states while retaining a highly coherent global memory structure.

\subsection{Memory-Manifold Expansion}
\begin{figure}[!htbp]
    \centering
    \includegraphics[width=1\linewidth]{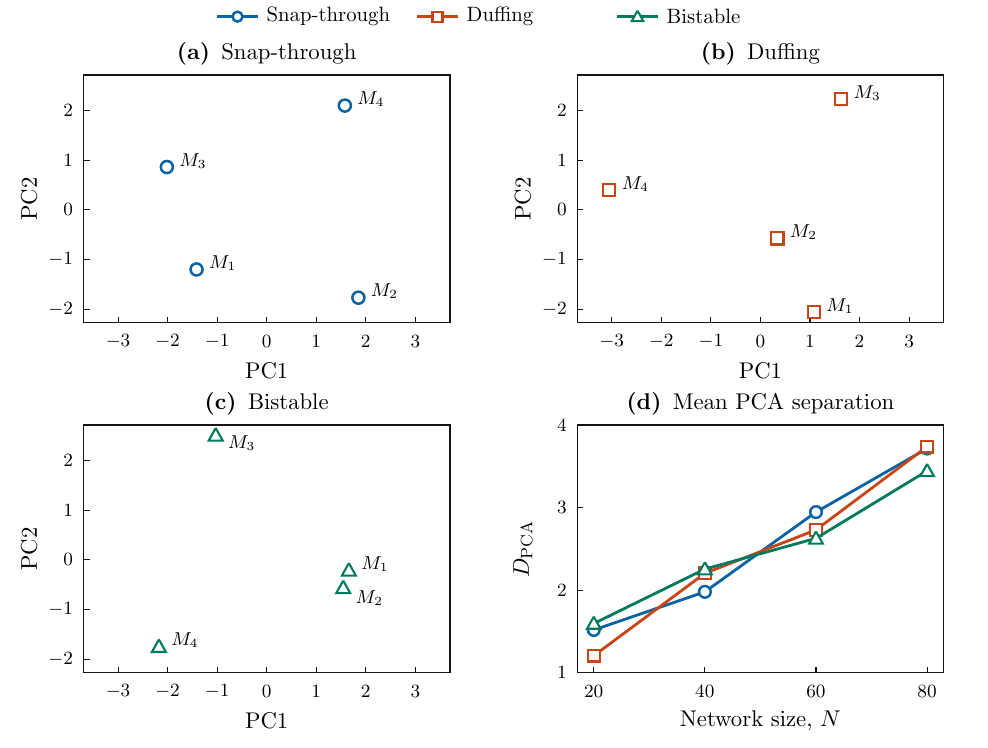}
    \caption{Expansion of the learned memory manifold. (a--c) Principal-component projections of the four learned memories for snap-through, Duffing and bistable neurons, respectively, for a representative network (\(N=80\), \(p_{\rm edge}=0.05\)). In all cases, the memories occupy distinct regions of the reduced memory space, indicating the emergence of well-separated attractor states despite the different local nonlinear potentials. (d) Mean pairwise separation in principal-component space, \(D_{\mathrm{PCA}}\), as a function of network size. For all three neuron models, the characteristic distance between memories increases with \(N\), demonstrating a progressive expansion of the learned memory manifold. Combined with the high overlaps of Fig.~\ref{fig:finistesizescaling} and the near-unity recall of Fig.~\ref{fig:associativerecall}, these results indicate that larger adaptive networks generate memory manifolds of increasing geometric extent while preserving strong global correlations and robust retrieval performance.}
    \label{fig:memorymanifold}
\end{figure}

The geometric growth of memory space may be quantified through the mean separation between memories in PCA space:

\begin{equation} D_{\rm PCA} = \frac{2}{M(M-1)} \sum_{i<j} \left\| \mathbf a_i-\mathbf a_j \right\|
\label{eq:DPCA}
\end{equation}

where \(\mathbf a_i\) denotes the PCA coordinates of memory \(i\). Figure~\ref{fig:memorymanifold} reports \(D_{\rm PCA}\) as a function of network size for Duffing, snap-through and bistable neurons. For all three neuron classes, the characteristic separation between memories increases monotonically with \(N\), indicating that the memory manifold expands as additional degrees of freedom become available.

The finite-size evolution of the overlap and distance measures reveals a nontrivial organization of the learned states. The mean overlap:

\begin{equation}
    \langle Q\rangle = \frac{2}{M(M-1)} \sum_{i<j} Q_{ij}
\end{equation}

remains approximately constant over the investigated range of network sizes, while the overlap variability:

\begin{equation}
    \sigma_Q = \sqrt{ \frac{2}{M(M-1)} \sum_{i<j} \left( Q_{ij}-\langle Q\rangle \right)^2 }
\end{equation}

decreases systematically with increasing \(N\). At the same time, the mean pairwise memory distance:

\begin{equation}
    \overline D = \frac{2}{M(M-1)} \sum_{i<j} D_{ij}
\end{equation}

and the PCA separation \(D_{\rm PCA}\) both increase. More details on the geometric interpretation of memory overlap and distance can be found at Appendix ~\ref{app:geometry}.

Taken together, these results indicate that increasing network size expands the accessible memory manifold while preserving a high degree of correlation between memories. The learned states therefore become progressively more separated in memory space without exhibiting a corresponding decrease in average similarity. One possible interpretation is that the adaptive network develops a shared large-scale memory structure together with memory-specific variations. Although the detailed geometry of the underlying manifold cannot be uniquely determined from the present simulations, the robust observation is that the characteristic scale of the memory manifold increases with
network size, while the average overlap remains high. The significance of this behaviour becomes clear when compared with the recall analysis of Fig.~\ref{fig:associativerecall}. Despite the increasing separation of the memory states, the retrieval performance remains close to unity across all investigated network sizes and neuron potentials. The additional degrees of freedom therefore appear to be used primarily to reorganize memory space into memory manifolds of increasing geometric extent. This behaviour is consistent with the emergence of a correlated memory manifold whose geometry becomes progressively richer as the network grows. Also, the normalized-distance analysis of Appendix~\ref{app:normalizedmemoryseparation} indicates that the
relative angular organisation of the memory states changes only
weakly with network size. Consequently, the increase in raw memory
distances and PCA separation should be interpreted primarily as an
expansion of the accessible memory manifold.

\subsection{Robustness of Memory Reconstruction}
\begin{figure}[!htbp]
    \centering
    \includegraphics[width=1\linewidth]{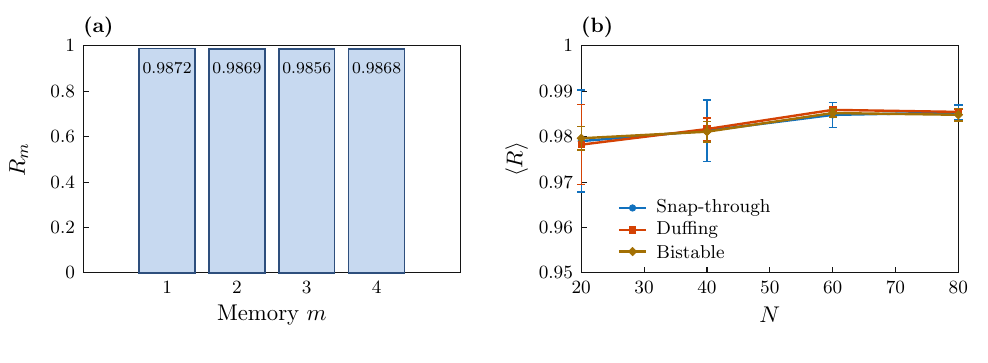}
    \caption{Recall similarity performance of the adaptive mechanical network. (a) Recall coefficients \(R_m\) for the four learned memories obtained from partial cues in a representative network (\(N=80\), \(p_{\rm edge}=0.05\)). All memories are recovered with near-unity similarity, indicating high similarity between the recalled and stored memory states. (b) Mean recall \(\langle R\rangle\) and standard deviation as a function of network size for snap-through, Duffing and bistable neurons. The retrieval accuracy remains nearly constant as the network size increases from \(N=20\) to \(N=80\), while only weak variations are observed across the different neuron potentials. These results indicate that memory reconstruction is a robust collective property of the adaptive synaptic learning mechanism and is largely insensitive to both finite-size effects and the specific form of the local nonlinear mechanical potential.}
    \label{fig:associativerecall}
\end{figure}

The expansion of the memory manifold observed in Fig.~\ref{fig:memorymanifold} naturally raises the question of whether increasing memory differentiation affects the ability of the network to retrieve stored states. The existence of distinct memory states is not by itself sufficient to establish useful memory storage. A second requirement is the ability to recover learned memories reliably from incomplete information. Fig. ~\ref{fig:associativerecall} summarizes the memory reconstruction performance of the adaptive network. For each learned memory, a partial cue is supplied and the resulting memory state is compared with the corresponding trained memory using the recall coefficient:

\begin{equation}
R_m = \frac{ \boldsymbol{\zeta}_{\rm recall}^{T} \boldsymbol{\zeta}^{(m)} }{ \|\boldsymbol{\zeta}_{\rm recall}\| \, \|\boldsymbol{\zeta}^{(m)}\| }.\label{eq:recall}
\end{equation}

The recall coefficients remain close to unity for all learned memories, indicating high similarity between recalled and stored memory
states. The robustness of recall was further examined by varying both the network size and the neuron potential. As shown in Fig.~\ref{fig:associativerecall}(b) and Figs.~\ref{fig:app_recall_snap}--\ref{fig:app_recall_bistable}, the mean recall $\langle R\rangle$  remains almost constant as the network size increases from \(N=20\) to \(N=80\). Similarly, only weak variations are observed between Duffing, snap-through and bistable neurons. This behaviour is particularly significant when considered together with the finite-size results of Figs.~\ref{fig:finistesizescaling} and \ref{fig:memorymanifold}. While the memory manifold expands and the characteristic separation between memories increases with network size, the retrieval performance remains essentially unchanged. The network therefore develops increasingly differentiated memory states without sacrificing recall accuracy. This observation suggests that memory retrieval is governed primarily by the adaptive synaptic dynamics and is largely independent of the detailed form of the local neuron potential. Taken together, Figs.~\ref{fig:finistesizescaling}--\ref{fig:associativerecall} indicate that larger adaptive networks develop richer memory geometries while preserving a strongly correlated shared memory structure and near-perfect recall similarity.

Additional sensitivity analyses with respect to the learning number \(\mathcal R=H/\Lambda\) and the adaptive damping parameter \(\gamma_c\) are reported in Appendix ~\ref{app:sensitivity} and Fig. ~\ref{fig:app_sensitivity}, and demonstrate that the principal memory-formation and recall mechanisms remain robust under moderate parameter variations. Sensitivity analyses with respect to the forcing amplitude \(\Pi_p\) and dimensionless forcing frequency \(\Omega\) are also presented in Appendix~\ref{app:sensitivity_PoOmega} (Fig.~\ref{fig:app_fig_sensitivity_P0Omega}). The final memory content exhibits only weak variations across the investigated ranges, while the recall remains close to unity in all cases. The absence of a strongly resonant or narrowly tuned operating regime indicates that the learned states arise primarily from the internal adaptive memory dynamics rather than from a particular choice of external excitation. This observation supports the interpretation that memory formation is controlled by the evolution of the adaptive synaptic variables, with the forcing acting principally as a trigger for synaptic activity rather than as a mechanism determining the resulting memory organization.

Additional analyses reported in Appendix \ref{app:sens_learning_boundaries} show that memory formation vanishes when activity-dependent reinforcement is removed, confirming that the adaptive synaptic learning mechanism is necessary for the emergence of retrievable memories. Appendix \ref{app:local_robustness} further shows that increasing reinforcement enlarges the effective attraction basins of the learned memories, suggesting that stronger learning primarily improves memory robustness, rather than recall accuracy itself.

Taken together, Figs.~\ref{fig:finistesizescaling}--\ref{fig:associativerecall} reveal three simultaneous trends: (i) memory overlap remains high, (ii) memory separation increases with network size, and (iii) memory reconstruction remains nearly constant. These observations indicate that increasing network size does not simply strengthen stored memories, but instead reorganizes memory space into progressively more differentiated configurations while preserving a highly correlated global structure.

\subsection{Thermodynamic Interpretation and Limitations}
The adaptive learning law adopted in the present work should be
viewed as a phenomenological constitutive model rather than a
complete thermodynamic theory. The local relaxation term \(-\Pi\Phi'(\zeta_e)\) drives the memory variable toward minima of the bare memory landscape, while \(-\Lambda\zeta_e\) introduces additional relaxation. Together these terms give the gradient flow of the effective potential in Eq.~\eqref{eq:effectiveMemoryLandscape} when reinforcement is absent.
The dimensional damping law in Eq.~\eqref{eq:ce} gives a non-negative local dissipation rate \(\mathcal D_e=c_e(z_e)\dot y_e^{\,2}\).

The reinforcement term \(H(v'_e)^2\) represents the principal phenomenological ingredient of the model.
This contribution is motivated by activity-dependent internal-state
evolution in memristive systems and their mechanical analogues
\cite{Chua1971,ChuaKang1976,Pei2015}, but is not derived from a
formal free-energy imbalance, a Coleman--Noll procedure or an
equivalent thermodynamic framework. Instead, it acts as a
memory-generation mechanism driven by local synaptic activity.

Accordingly, the effective mechanical--memory energy
\(\mathcal E\) introduced in Eq.~(\ref{eq:effectiveEnergy}) should
not be interpreted as a strict Lyapunov functional. Rather, it
provides a useful energetic description of the coupled evolution of
mechanical activity, memory formation and forgetting. An important
consequence is that the memory variable \(\zeta_e\) should be
viewed as a phenomenological adaptive state rather than a fully
thermodynamic internal variable. While the dissipation associated
with the neuron and synaptic dynamics is well defined, the present
formulation does not provide a unique partition between stored and
dissipated energy associated with the reinforcement process.

The model nevertheless guarantees bounded memory evolution, while remaining intentionally agnostic
concerning the microscopic mechanisms responsible for reinforcement.
The learned states discussed throughout the paper should therefore
be interpreted as dynamically maintained memory configurations
arising from the balance between reinforcement and forgetting,
rather than as equilibrium states obtained from a complete
thermodynamic theory. Deriving the learning dynamics from an
explicit thermodynamic framework or from experimentally
characterized microstructural processes remains an important
direction for future work.

\section{Conclusions} 
We have investigated adaptive mechanical networks composed of nonlinear oscillators coupled through memristive synapses with internal memory variables. The proposed framework combines activity-dependent reinforcement, forgetting and a multistable memory landscape, allowing learned memory states to emerge directly from adaptive network dynamics.

The principal result is that increasing network size produces
memory manifolds of progressively larger geometric extent, while
preserving high overlap and robust memory reconstruction. Although the memory states become increasingly distinguishable in the original memory space and in their principal-component representation, the mean overlap remains high and the recall performance remains close to unity. These results suggest that larger adaptive networks use additional degrees of freedom primarily to reorganize the geometry of memory space, rather than simply increase memory magnitude.

The observed behaviour is robust across Duffing, bistable and snap-through neurons and depends only weakly on graph density. Sensitivity analyses indicate that the principal observables remain stable under moderate variations of both the adaptive-learning parameters and the forcing protocol. Additional learning-boundary and basin-robustness analyses further suggest that reinforcement is required for memory formation and primarily influences the stability of learned states rather than the recall accuracy itself. 

The present formulation should nevertheless be regarded as a phenomenological framework. The memory evolution law and associated multistable landscape are introduced phenomenologically, and experimental realizations remain to be developed. Future work should investigate memory-capacity limits, transition networks between learned states, experimentally realizable adaptive mechanical architectures and continuum descriptions of adaptive mechanical media.

Overall, the results indicate that local adaptive interactions are sufficient to generate memory manifolds of increasing geometric extent within mechanical networks, providing a useful framework for studying memory formation and organization in adaptive mechanical systems.

\section*{Acknowledgement}
The work has been supported by the ERC-H2020-AdG 101020715 NEUROMETA project. Alhembar acknowledges the financial support from Khalifa University, United Arab Emirates, through its faculty-track postdoctoral program. The authors acknowledge the use of Microsoft Copilot and OpenAI Codex as assistive tools for software development, numerical post-processing and manuscript preparation. All model development, simulation, analysis and interpretation were performed and verified by the authors.

\appendix
\numberwithin{figure}{section}

\section{Derivation of the Dimensionless Model}
\label{app:nondim}

Using the time and coordinate scales in Eqs.~\eqref{eq:time-scale} and~\eqref{eq:coordinate-scales} gives \(\dot x_i=x_c\omega_n u'_i\) and \(\ddot x_i=x_c\omega_n^2 u''_i\). Dividing the dimensional neuron equation~\eqref{eq:dimNeuron} by
\(k_n x_c\), one obtains:

\begin{equation}
    u_i''
    +
    \frac{c_n}
         {\sqrt{k_n m_n}}
    u_i'
    +
    \frac{1}{k_n x_c^2}
    \frac{\partial U_d(x_c u_i)}{\partial u_i}
    =
    \sum_e B_{ie}
    \frac{F_e}{k_n x_c}
    +
    \frac{P_i}{k_n x_c}.
\end{equation}

With the force scale in Eq.~\eqref{eq:force-scale}, the damping ratio in Table~\ref{tab:nondimgroups} and the dimensionless network potential

\begin{equation}
    U(\mathbf u)
    =
    \sum_{i=1}^{N}\frac{U_d(x_c u_i)}{k_n x_c^2},
    \label{app:eq_Unond}
\end{equation}

one obtains Eq.~\eqref{eq:nond_mech_net}. Dividing the dimensional synapse equation~\eqref{eq:dimSynapse} by \(k_n x_c\) and using \(\hat c_e=c_e(z_2\zeta_e)/(m_n\omega_n)\) gives Eq.~\eqref{eq:nond_memory_net}, with \(\mu_s,\kappa_s,\Gamma\) as defined in Table~\ref{tab:nondimgroups}.

Substituting \(z_e=z_2\zeta_e\) and \(\dot y_e=x_c\omega_n v'_e\) into the dimensional memory law~\eqref{eq:memory} gives
\begin{equation}
 z_2\omega_n\zeta'_e=-A z_2^5\Phi'(\zeta_e)-\lambda z_2\zeta_e
                       +\eta x_c^2\omega_n^2(v'_e)^2.
\end{equation}
Division by \(z_2\omega_n\) yields the coefficients \(\Pi,\Lambda,H\) in Table~\ref{tab:nondimgroups}.
The factor \(z_2^4\) arises because the derivative of the sextic memory potential scales as \(z^5\), while the memory variable is normalized by \(z_2\).

Specifically, setting \(\rho_1=z_1/z_2\) in Eq.~\eqref{eq:memorypotential} gives \(\Phi_d(z_2\zeta)=z_2^6\Phi(\zeta)\), with the single-synapse potential defined in Eq.~\eqref{eq:memoryLandscape}. Applying the same rescaling to every synapse gives Eq.~\eqref{eq:nond_memory_leaning}.

\section{Numerical Simulation Details} \label{app:numerics} 

All numerical simulations were performed in MATLAB R2025b (MathWorks, Natick, MA, USA). The non-dimensional governing equations of the adaptive mechanical network were integrated using the variable-order, variable-step stiff solver \texttt{ode15s}, which is based on numerical differentiation formulas and is widely used for the numerical solution of stiff ordinary differential equations \cite{ShampineReichelt1997}.
The adaptive mechanical networks were constructed using undirected random graphs generated according to the Erd\H{o}s--R\'enyi random graph model \cite{Erdos1959,Gilbert1959}. For a network containing \(N\) neurons, each potential connection was introduced independently with probability \(p_{\rm edge}\). The resulting adjacency matrix was subsequently symmetrized and used to construct the incidence matrix \(\mathbf B\) appearing in the governing equations. The simulations reported in this work considered network sizes $N=20,\;40,\;60,\;80$, nondimensional force $\Pi_p=2$, nondimensional frequency $\Omega=1.1$ and connection probabilities $p_{\rm edge} = 0.05,\;0.10,\;0.20$. These values were selected to investigate the influence of both network size and graph density while maintaining computationally tractable simulations. The majority of the main-text figures were generated using the reference configuration (\(N=80\), \(p_{\rm edge}=0.05, \Pi_p=2 \text{ and } \Omega=1.1\)). The remaining values were employed solely for finite-size and density robustness studies.

The normalized activation coefficient is \(a=\alpha_a x_c\). Unless otherwise stated, the reported baseline parameters are:
\begin{align} \mu_s &= 0.20, & \kappa_s &= 2.0, & \Gamma &= 4.0, \\ \alpha_a &= 2.0, & H &= 0.15, & \Lambda &= 0.02, \\ \Pi &= 0.02, & c_0 &= 0.05, & \gamma_c &= 1.0 .
\end{align}
The memory-landscape parameter was fixed to $ \rho_1 = 0.40$. These values were found to produce stable adaptive dynamics, persistent memory formation and robust memory reconstruction over a broad range of network sizes and neuron models. Three classes of nonlinear neuron were considered throughout the study: Duffing, Snap-through and Bistable neurons. The comparison between these models was performed to assess the extent to which learning and memory formation depend on the local nonlinear dynamics.

Four target memories were generated by applying localized excitations to selected neuron pairs, \(\{1,2\}\), \(\{3,6\}\), \(\{10,14\}\), and \(\{5,17\}\). For each pattern, the adaptive network was integrated until the memory variables reached a stationary state. The resulting synaptic memory field $\boldsymbol{\zeta}=(\zeta_1,\ldots,\zeta_E)^T$ was then stored as the learned representation of the corresponding memory.

The collection of learned memories was interpreted as a set of points in an \(E\)-dimensional memory space. Principal-component analysis (PCA) was employed to visualize the resulting memory manifold \cite{Jolliffe2002}. The mean pairwise PCA separation and cosine overlap were computed from Eqs.~\eqref{eq:DPCA} and~\eqref{eq:overlap}.

To evaluate memory reconstruction, the network was excited using a partial cue corresponding to one component of a previously learned pattern. The resulting memory state was compared with the stored target using the recall coefficient in Eq.~\eqref{eq:recall}. For nonzero vectors, \(R_m=1\) corresponds to identical directions in memory space.

To assess the sensitivity of the adaptive learning mechanism, the learning number $\mathcal R=H/\Lambda$ and the adaptive damping amplitude \(\gamma_c\) were varied around their baseline values. The corresponding changes in memory content and retrieval performance are reported in Appendix Fig.~\ref{fig:app_sensitivity}. These analyses demonstrate that memory formation depends systematically on the competition between reinforcement and forgetting, as well as on the strength of adaptive synaptic dissipation. In contrast, memory reconstruction remains close to unity throughout the investigated parameter ranges, indicating that the reported attractor-memory behaviour is not the consequence of a narrowly tuned parameter set. Finally, the robustness of the principal conclusions was assessed through systematic variations of network size, graph density and neuron potential. The corresponding results are reported in Appendix Figs.~\ref{fig:app_PCA_snap}--\ref{fig:app_recall_bistable} and support the finite-size and universality analyses presented in the main text. Codes at datasets can be retrieved at the following URL: \href{https://doi.org/10.5281/zenodo.25051274}{https://doi.org/10.5281/zenodo.25051274}.

\section{Geometric Interpretation of Memory Overlap and Distance} \label{app:geometry}
The overlap matrix and distance matrix quantify complementary aspects of memory organization. Let the normalized memory vectors be:

\begin{equation}
\widehat{\boldsymbol\zeta}^{(i)} = \frac{\boldsymbol\zeta^{(i)}} {\|\boldsymbol\zeta^{(i)}\|}
\label{eq:normmemory}
\end{equation}

The overlap between memories \(i\) and \(j\) is then:
\begin{equation}
Q_{ij} = (\widehat{\boldsymbol\zeta}^{(i)})^T \widehat{\boldsymbol\zeta}^{(j)}
\label{eq:appendixoverlap} \end{equation}

which is equal to the cosine of the angle between the corresponding memory vectors. For normalized states, the Euclidean distance is:

\begin{equation}
d_{ij}^{\rm unit} = \left\| \widehat{\boldsymbol\zeta}^{(i)} - \widehat{\boldsymbol\zeta}^{(j)} \right\|
\end{equation}

Using:

\begin{equation}
\left\| \widehat{\boldsymbol\zeta}^{(i)} - \widehat{\boldsymbol\zeta}^{(j)} \right\|^2 = (\widehat{\boldsymbol\zeta}^{(i)})^T \widehat{\boldsymbol\zeta}^{(i)} + (\widehat{\boldsymbol\zeta}^{(j)})^T \widehat{\boldsymbol\zeta}^{(j)} - 2 (\widehat{\boldsymbol\zeta}^{(i)})^T \widehat{\boldsymbol\zeta}^{(j)}
\end{equation}

together with:
\begin{equation}
(\widehat{\boldsymbol\zeta}^{(i)})^T \widehat{\boldsymbol\zeta}^{(i)} = (\widehat{\boldsymbol\zeta}^{(j)})^T \widehat{\boldsymbol\zeta}^{(j)} = 1
\end{equation}

gives:

\begin{equation}
d_{ij}^{\rm unit} = \sqrt{2(1-Q_{ij})} 
\label{eq:normalizeddistance}
\end{equation}

\begin{figure}[!htbp]
    \centering
    \includegraphics[width=1\linewidth]{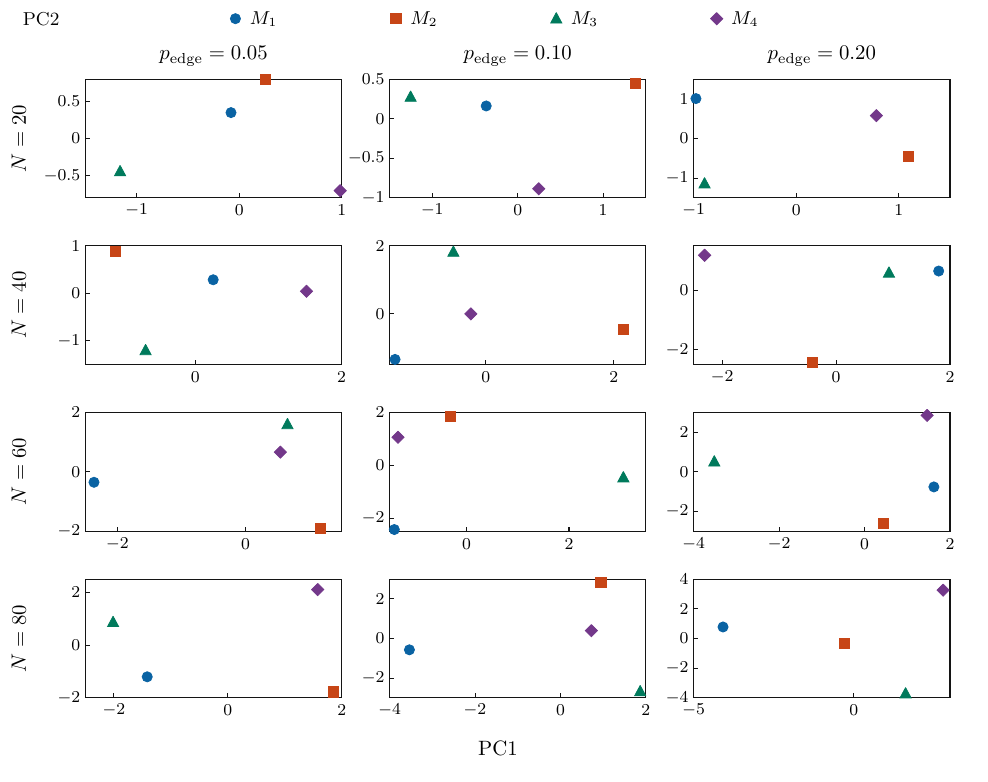}
    \caption{Principal-component projections of the learned memory states for snap-through neurons across network sizes and graph densities. Rows correspond to \(N=20,40,60,80\) and columns to \(p_{\rm edge}=0.05,0.10,0.20\). The four memories remain distinct throughout the investigated parameter range, demonstrating robust attractor formation. Increasing network size systematically enlarges the memory manifold and increases the geometric separation between memories, whereas changes in graph density have a comparatively weak influence on the overall memory-space organization. These observations support the finite-size scaling results presented in Fig.~\ref{fig:finistesizescaling} and indicate that memory differentiation is primarily a network-size effect.}
    \label{fig:app_PCA_snap}
\end{figure}

\begin{figure}[!htbp]
    \centering
    \includegraphics[width=1\linewidth]{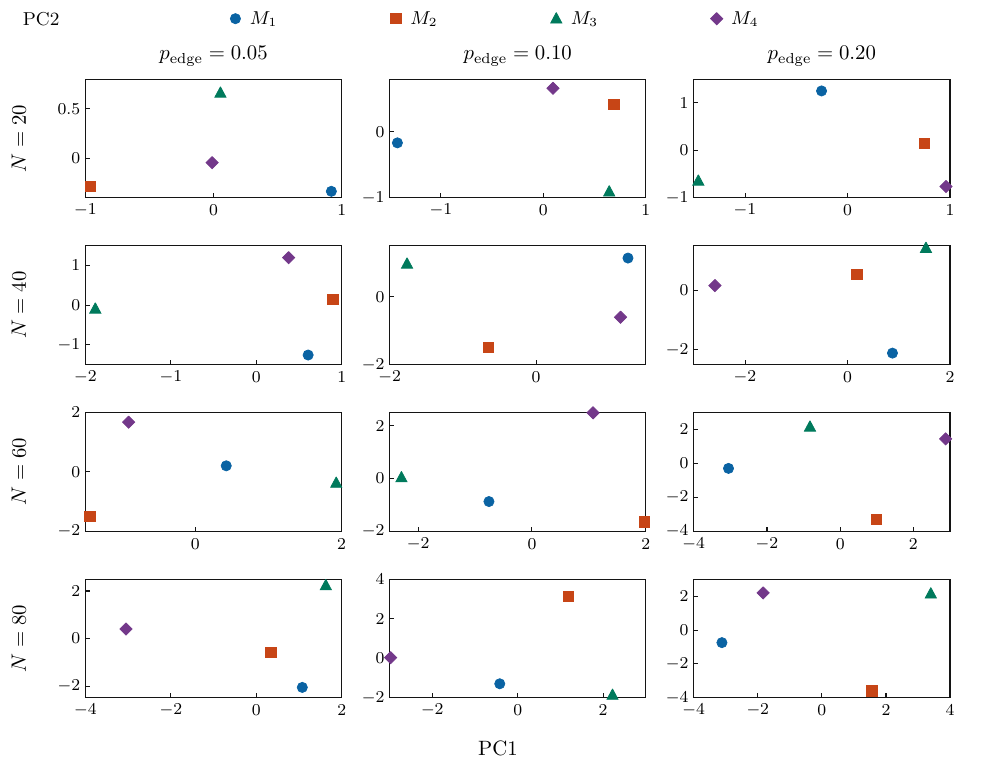}
    \caption{Principal-component projections of the learned memory states for Duffing neurons as a function of network size and graph density. Rows correspond to \(N=20,40,60,80\) and columns correspond to \(p_{\rm edge}=0.05,0.10,0.20\). The memories remain clearly separated across all investigated configurations, indicating robust attractor-memory formation. As the network size increases, the memory states occupy progressively larger regions of principal-component space, revealing a systematic expansion of the learned memory manifold. In contrast, the overall geometry exhibits only a weak dependence on graph density. The relatively smooth and symmetric organization of the memory states reflects the underlying Duffing dynamics while preserving the same qualitative scaling behaviour observed for the other neuron potentials.}
    \label{fig:app_PCA_duffing}
\end{figure}

\begin{figure}[!htbp]
    \centering
    \includegraphics[width=1\linewidth]{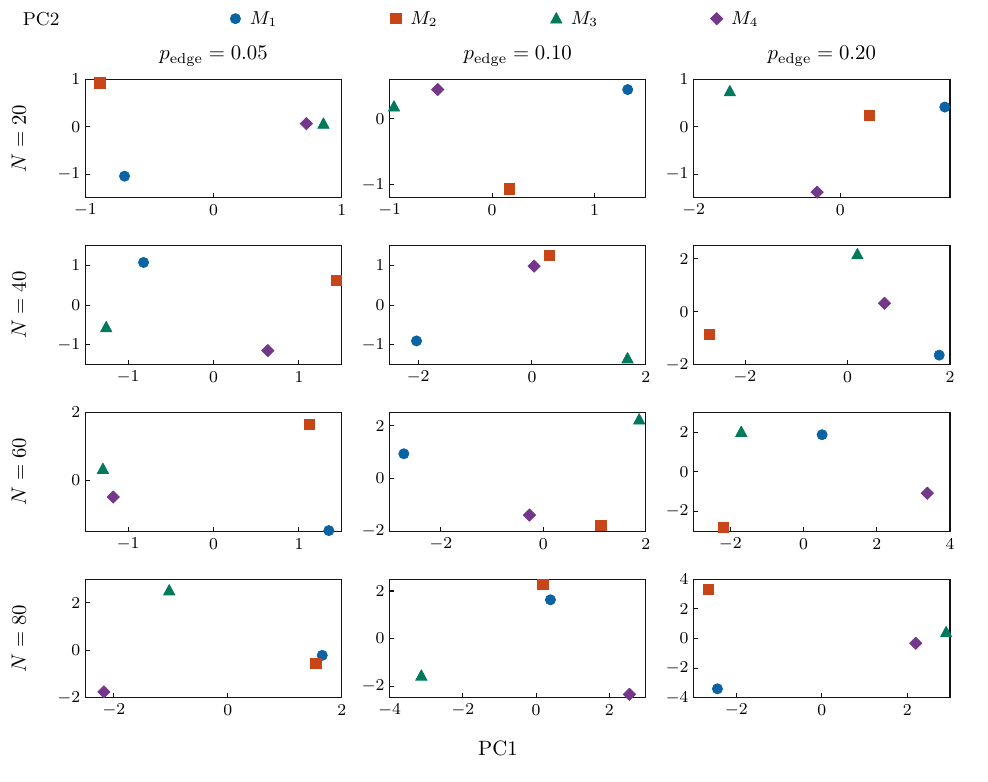}
    \caption{Principal-component projections of the learned memory states for bistable neurons across network sizes and graph densities. Rows correspond to \(N=20,40,60,80\), while columns correspond to \(p_{\rm edge}=0.05,0.10,0.20\). Each point represents one of the four learned memories projected onto the first two principal components of the memory space. Distinct memory states are observed throughout the investigated parameter range, demonstrating that attractor-memory formation persists despite variations in both network size and connectivity. As the number of neurons increases, the memories occupy progressively larger regions of principal-component space, indicating an expansion of the learned memory manifold and enhanced memory differentiation. Changes in graph density produce comparatively smaller modifications to the manifold geometry, suggesting that the organization of memory space is governed primarily by network size rather than connectivity. Together with the corresponding snap-through and Duffing results, these projections indicate that memory-manifold expansion is a robust feature of the adaptive learning mechanism and is not restricted to a specific form of local nonlinear dynamics.}
    \label{fig:app_PCA_bistable}
\end{figure}

\begin{figure}[!htbp]
    \centering
    \includegraphics[width=1\linewidth]{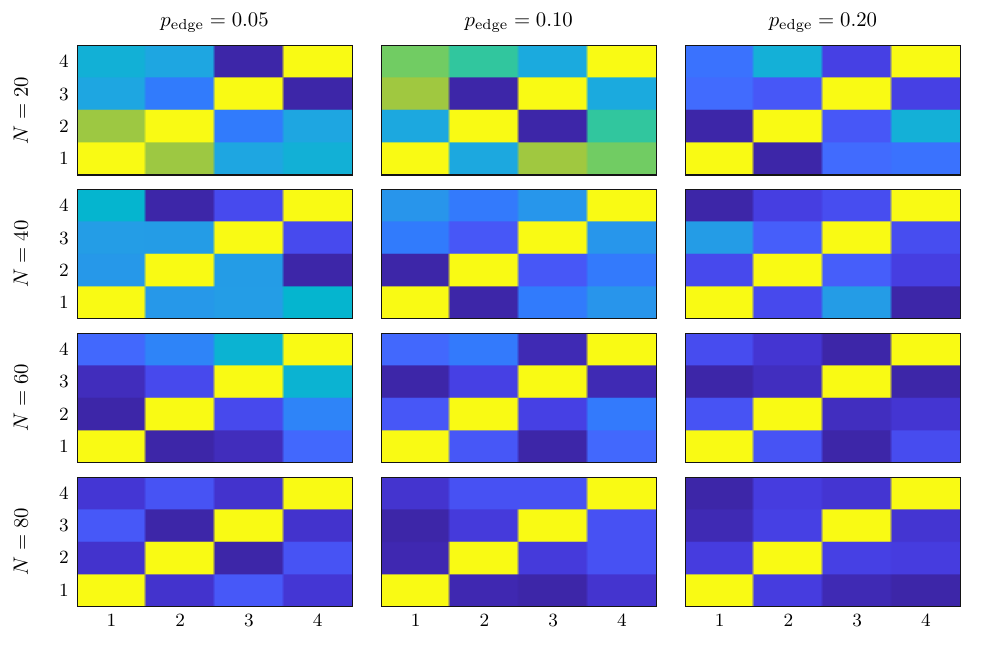}
    \caption{Pairwise memory-overlap matrices for snap-through neurons across network sizes and graph densities. Each yellow diagonal entry has \(Q_{ii}=1\). Blue denotes lower overlap within a panel. Figure~\ref{fig:finistesizescaling}(a,b) gives the quantitative comparison across network sizes. Rows correspond to \(N=20,40,60,80\), while columns correspond to \(p_{\rm edge}=0.05,0.10,0.20\). The overlap measure \(Q_{ij}\) quantifies the similarity between the learned memory states. Despite the increasing memory separation observed in the PCA landscapes (Appendix Fig.~\ref{fig:app_PCA_snap}), the overlap values remain uniformly high throughout the investigated parameter range, indicating that the memories are embedded within a strongly correlated shared memory structure. Increasing network size reduces the variability of the overlap patterns without significantly altering their average magnitude, supporting the interpretation that larger adaptive networks develop more organized memory manifolds while preserving strong global correlations.}
    \label{fig:app_overlapmatrix_snap}
\end{figure}

\begin{figure}[!htbp]
    \centering
    \includegraphics[width=1\linewidth]{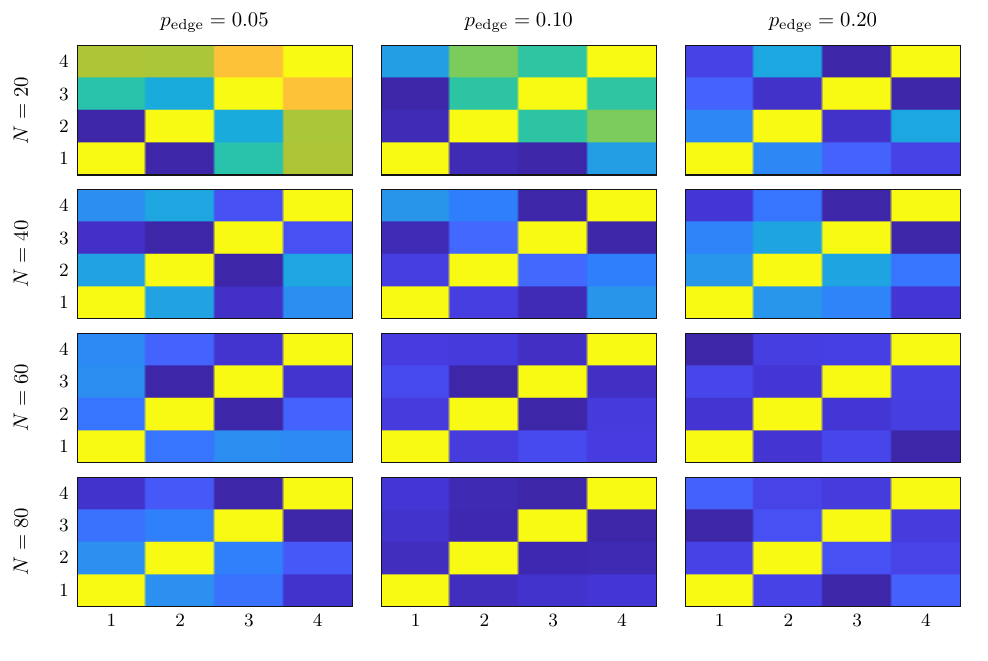}
    \caption{Pairwise memory-overlap matrices for Duffing neurons across network sizes and graph densities. Each panel is scaled from its smallest overlap (blue) to unity (yellow). Rows correspond to \(N=20,40,60,80\), while columns correspond to \(p_{\rm edge}=0.05,0.10,0.20\). The matrix elements \(Q_{ij}\) quantify the cosine similarity between pairs of learned memory states, with diagonal entries equal to unity. Distinct memories remain strongly correlated throughout the investigated parameter range, yielding uniformly high overlap values despite the increasing separation observed in the corresponding PCA landscapes (Appendix Fig.~\ref{fig:app_PCA_duffing}). As the network size increases, the overlap patterns become progressively more homogeneous, reflecting the decrease in overlap variability reported in Fig.~\ref{fig:finistesizescaling}. The comparatively weak influence of graph density indicates that the global organization of memory space is governed primarily by the adaptive learning dynamics and the number of available degrees of freedom rather than by the precise connectivity of the network. The relatively smooth and symmetric structure of the overlap matrices is consistent with the corresponding Duffing memory manifolds and with the presence of a shared memory structure.}
    \label{fig:app_overlapmatrix_duffing}
\end{figure}

\begin{figure}[!htbp]
    \centering
    \includegraphics[width=1\linewidth]{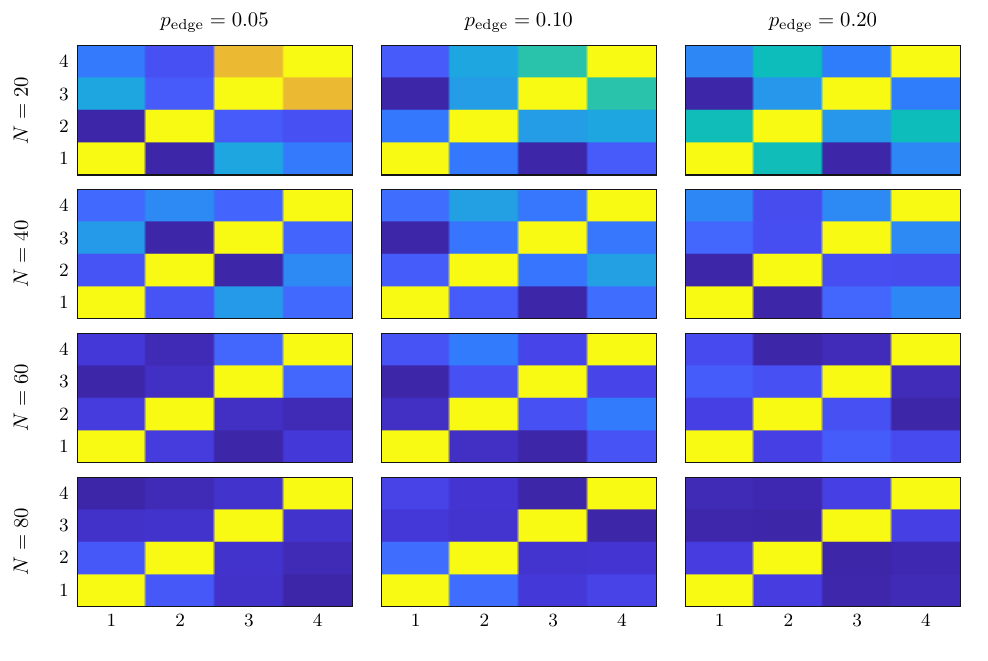}
    \caption{Pairwise memory-overlap matrices for bistable neurons across network sizes and graph densities. Each panel is scaled from its smallest overlap (blue) to unity (yellow). Rows correspond to \(N=20,40,60,80\), while columns correspond to \(p_{\rm edge}=0.05,0.10,0.20\). The matrix elements \(Q_{ij}\) quantify the cosine similarity between pairs of learned memory states, with diagonal entries equal to unity. Despite the multistable nature of the local neuron dynamics, the learned memories remain strongly correlated throughout the investigated parameter range, producing uniformly high overlap values. At the same time, the overlap patterns become progressively more homogeneous as the network size increases, consistent with the decreasing overlap variability reported in Fig.~\ref{fig:finistesizescaling}. When considered together with the PCA landscapes shown in Appendix Fig.~\ref{fig:app_PCA_bistable}, these results indicate that increasing network size promotes memory differentiation without destroying the strongly correlated global memory structure. The relatively weak dependence on graph density further suggests that the large-scale organization of memory space is governed primarily by the adaptive learning dynamics rather than by the precise network connectivity.}
    \label{fig:app_overlapmatrix_bistable}
\end{figure}

\begin{figure}[!htbp]
    \centering
    \includegraphics[width=1\linewidth]{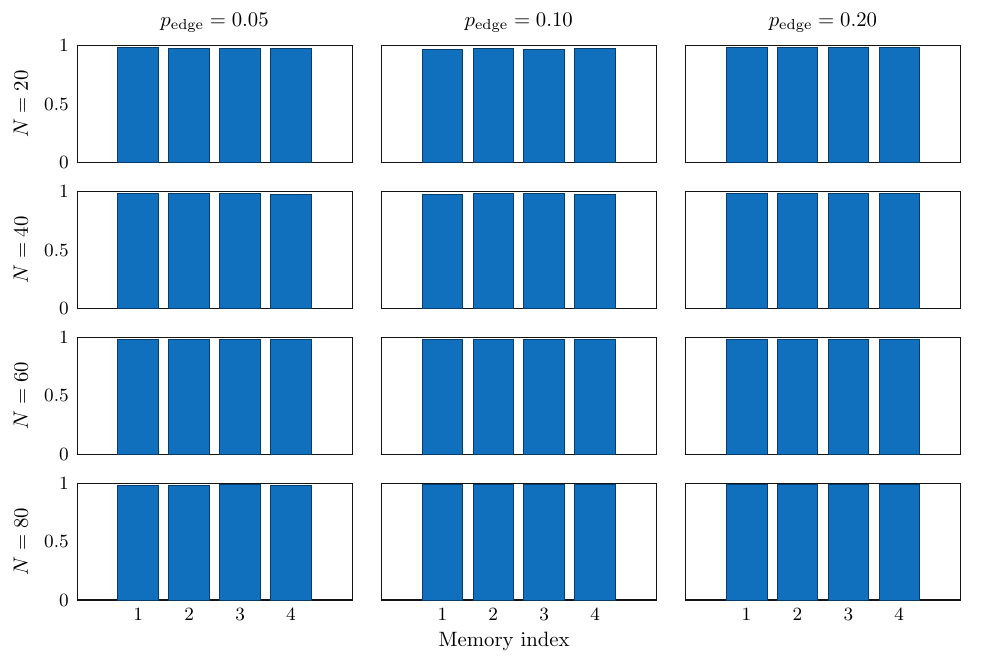}
    \caption{Recall similarity coefficients for networks with snap-through neurons across network sizes and graph densities. Rows correspond to \(N=20,40,60,80\), while columns correspond to \(p_{\rm edge}=0.05,0.10,0.20\). Each bar represents the recall coefficient \(R_m\) obtained by reconstructing a learned memory from a partial cue and comparing the resulting memory state with the corresponding trained memory. Recall values remain close to unity throughout the investigated parameter range, indicating robust retrieval of the stored memories. Neither increasing the network size nor varying the graph density produces a significant degradation in recall performance, suggesting that associative memory retrieval is a stable collective property of the adaptive learning dynamics. These results support the finite-size analysis presented in Fig.~\ref{fig:associativerecall} and demonstrate that the learned attractor states remain reliably accessible across a broad range of network architectures.}
    \label{fig:app_recall_snap}
\end{figure}

\begin{figure}[!htbp]
    \centering
    \includegraphics[width=1\linewidth]{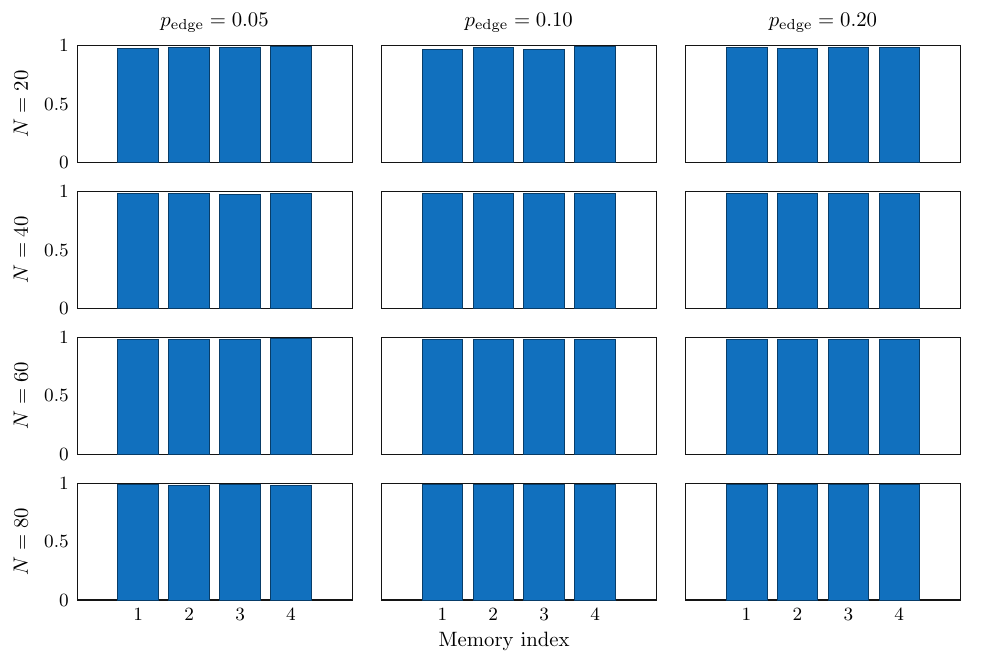}
    \caption{Associative recall coefficients for networks with Duffing neurons across network sizes and graph densities. Rows correspond to \(N=20,40,60,80\), while columns correspond to \(p_{\rm edge}=0.05,0.10,0.20\). Each bar represents the recall coefficient \(R_m\) obtained by reconstructing a learned memory from a partial cue and comparing the resulting memory state with the corresponding trained memory. The recall values remain consistently close to unity across all investigated network sizes and connectivity densities, indicating robust retrieval of the stored memories. The absence of a significant dependence on either \(N\) or \(p_{\rm edge}\) suggests that memory reconstruction is largely controlled by the adaptive synaptic learning mechanism rather than the specific network architecture. Together with the overlap matrices (Appendix Fig.~\ref{fig:app_overlapmatrix_duffing}) and PCA landscapes (Appendix Fig.~\ref{fig:app_PCA_duffing}), these results demonstrate that the Duffing network maintains highly reliable retrieval despite the increasing differentiation of the memory manifold with network size.}
    \label{fig:app_recall_duffing}
\end{figure}

\begin{figure}[!htbp]
    \centering
    \includegraphics[width=1\linewidth]{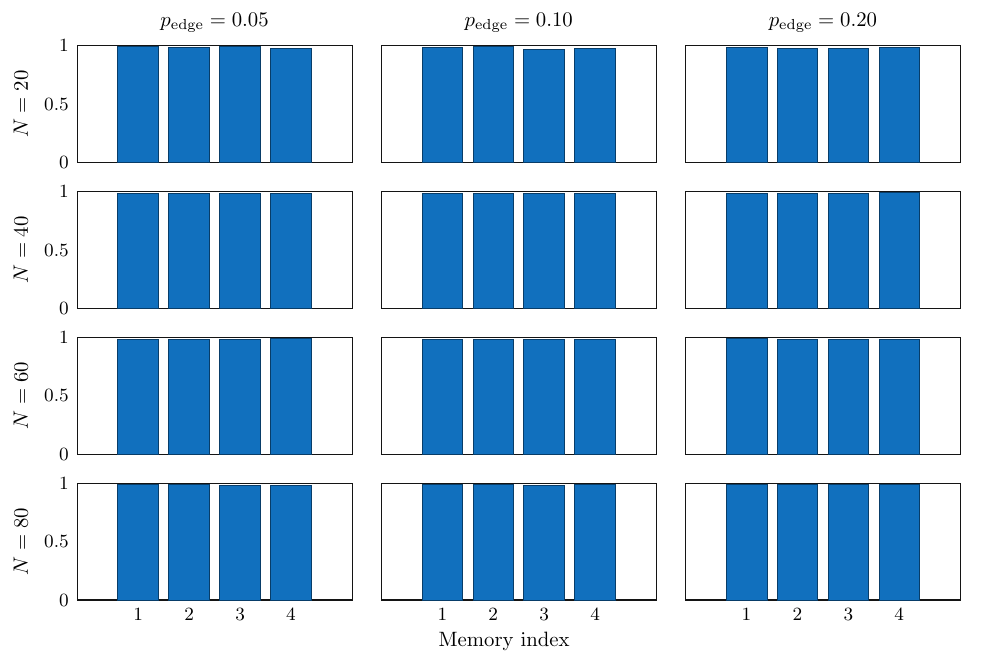}
    \caption{Associative recall coefficients for networks with bistable neurons across network sizes and graph densities. Rows correspond to \(N=20,40,60,80\), while columns correspond to \(p_{\rm edge}=0.05,0.10,0.20\). Each bar represents the recall coefficient \(R_m\) obtained by reconstructing a learned memory from a partial cue and comparing the resulting memory state with the corresponding trained memory. Near-unity recall values are observed throughout the investigated parameter range, demonstrating reliable retrieval of the stored memories despite the multistable nature of the local neuron dynamics. Neither increasing network size nor varying graph density produces a significant reduction in recall performance, indicating that memory retrieval is robust with respect to both network architecture and local nonlinear potential. Together with the overlap matrices (Appendix Fig.~\ref{fig:app_overlapmatrix_bistable}) and PCA landscapes (Appendix Fig.~\ref{fig:app_PCA_bistable}), these results show that the adaptive synaptic learning mechanism maintains highly reliable attractor memories while supporting the progressive differentiation of the memory manifold as the network size increases.}
    \label{fig:app_recall_bistable}
\end{figure}

Equation~(\ref{eq:normalizeddistance}) shows that overlap and distance become directly related only when the memory vectors are normalized. However, the raw distances reported in the main text are computed from the original memory vectors rather than their normalized counterparts. Consequently, the overlap matrix measures angular similarity, whereas the distance matrix and PCA projections are additionally sensitive to memory amplitudes. This distinction explains how high overlap values can coexist with substantial geometric separation in the memory manifolds reported in Figs.~\ref{fig:memorygeometryr} and~\ref{fig:finistesizescaling}. Figures~\ref{fig:app_PCA_snap}--\ref{fig:app_PCA_bistable}, \ref{fig:app_overlapmatrix_snap}--\ref{fig:app_overlapmatrix_bistable}, and \ref{fig:app_recall_snap}--\ref{fig:app_recall_bistable} show the PCA projections, overlaps and recall coefficients, respectively, for the same range of network sizes and densities.

\clearpage
\section{Sensitivity to Learning and Adaptive Damping Parameters}\label{app:sensitivity}
\begin{figure}[!htbp]
    \centering
    \includegraphics[width=1\linewidth]{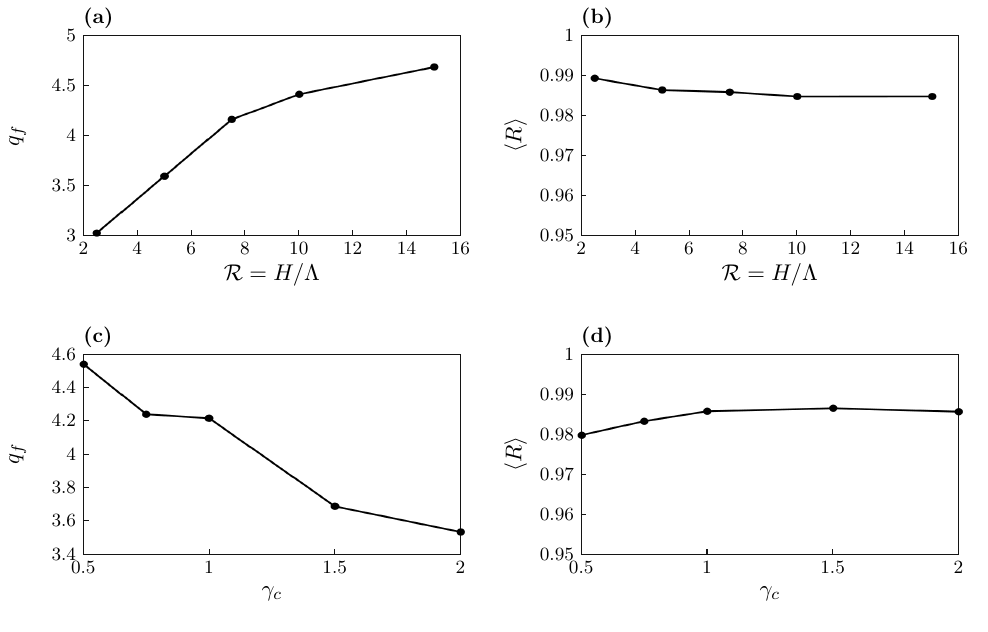}
    \caption{Sensitivity of memory formation and retrieval to the principal adaptive-learning parameters. (a) Final memory content \(q_f\) as a function of the learning number \(\mathcal R=H/\Lambda\). (b) Mean recall \(\langle R\rangle\) as a function of \(\mathcal R\). (c) Final memory content \(q_f\) as a function of the adaptive damping amplitude \(\gamma_c\). (d) Mean recall \(\langle R\rangle\) as a function of \(\gamma_c\). Increasing the learning number raises memory content and slightly reduces mean recall. Increasing the damping amplitude lowers memory content, while mean recall rises slightly before a small decrease at the largest amplitude.}
    \label{fig:app_sensitivity}
\end{figure}

Figure~\ref{fig:app_sensitivity} examines the influence of the two parameters most closely associated with adaptive learning, namely the learning number $\mathcal R=H/\Lambda$ and the adaptive damping amplitude \(\gamma_c\). As shown in Fig.~\ref{fig:app_sensitivity}(a), the final memory content increases monotonically with \(\mathcal R\). Increasing the relative strength of reinforcement therefore enables the network to populate higher-memory regions of the multistable landscape and promotes the formation of more strongly developed memory states. This observation supports the interpretation of \(\mathcal R\) as the principal parameter controlling memory accumulation. Figure~\ref{fig:app_sensitivity}(b) shows that mean recall decreases slightly as the learning number increases, from about 0.990 to 0.985. The influence of the adaptive damping amplitude is shown in Fig.~\ref{fig:app_sensitivity}(c,d). Increasing \(\gamma_c\) systematically reduces the final memory content. This trend is consistent with the governing equations, since larger adaptive damping suppresses synaptic motion and therefore reduces the activity-dependent reinforcement term proportional to \((v'_e)^2\). Mean recall in Fig.~\ref{fig:app_sensitivity}(d) rises from about 0.980 to 0.986 and then decreases slightly at the largest damping amplitude. The retrieval performance therefore exhibits significantly lower sensitivity than the memory content itself. Taken together, these results indicate that the quantity of stored memory is controlled by the balance between reinforcement, forgetting and adaptive dissipation, while recall similarity remains robust throughout the explored parameter range. The memories are therefore not the consequence of a narrowly tuned parameter set but emerge over a broad region of parameter space.

\section{Sensitivity to Forcing amplitude and Frequency}\label{app:sensitivity_PoOmega}
\begin{figure}[!htbp]
    \centering
    \includegraphics[width=1\linewidth]{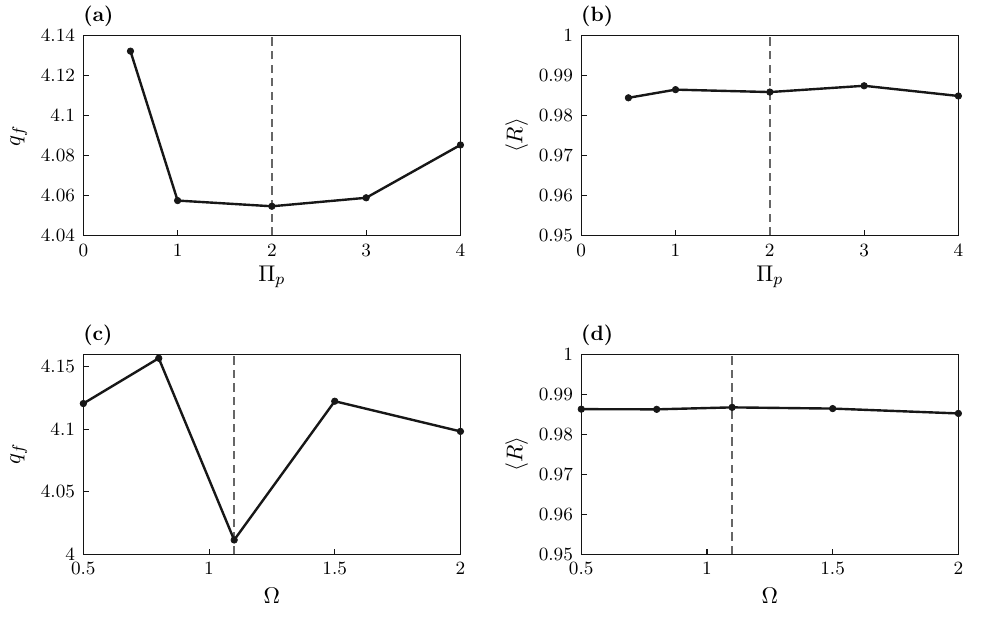}
    \caption{Sensitivity of memory formation and retrieval to variations in the external training protocol for a representative snap-through network (\(N=80\), \(p_{\rm edge}=0.05\)). (a) Final memory content \(q_f\) as a function of the forcing amplitude $\Pi_p$. (b) Mean recall coefficient \(\langle R\rangle\) as a function of \(\Pi_p\). (c) Final memory content \(q_f\) as a function of the dimensionless forcing frequency \(\Omega\). (d) Mean recall coefficient \(\langle R\rangle\) as a function of \(\Omega\). The vertical dashed lines indicate the baseline forcing parameters (\(\Pi_p=2\), \(\Omega=1.1\)) used throughout the main text. Only modest variations in the final memory content are observed across the investigated ranges of forcing amplitude and frequency, while the recall remains close to unity in all cases. No sharply tuned forcing amplitude or resonant frequency is required for the emergence of learned states, indicating that memory formation and retrieval are governed primarily by the internal adaptive dynamics of the network rather than by the precise details of the external excitation.}
    \label{fig:app_fig_sensitivity_P0Omega}
\end{figure}

Figure~\ref{fig:app_fig_sensitivity_P0Omega} examines the influence of the external training protocol on memory formation and recall. Variations in both the forcing amplitude \(\Pi_p\) and the dimensionless forcing frequency \(\Omega\) produce only modest changes in the final memory content \(q_f\), while the mean recall coefficient remains nearly constant throughout the investigated ranges. In particular, no sharply defined forcing amplitude or resonant frequency is required for the emergence of learned states. These observations suggest that memory formation is governed primarily by the internal adaptive dynamics of the network rather than by the precise characteristics of the external excitation. The learned states therefore appear robust with respect to moderate variations in both the intensity and timescale of the training protocol.

\section{Sensitivity to Learning Boundaries}\label{app:sens_learning_boundaries}
\begin{figure}[!htbp]
    \centering
    \includegraphics[width=1\linewidth]{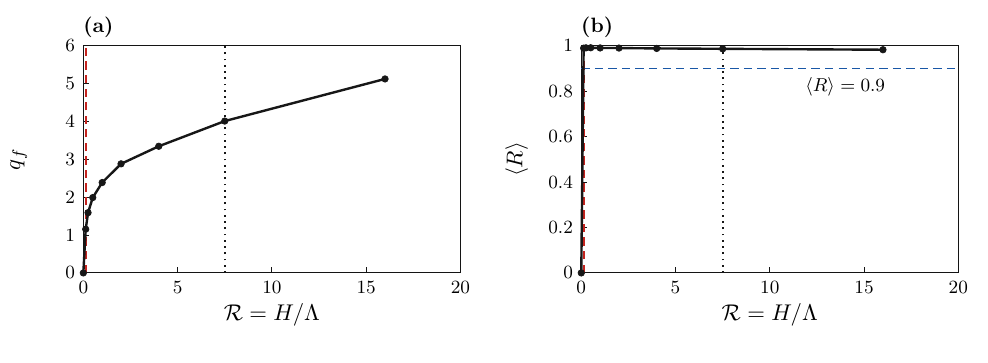}
    \caption{Sensitivity of memory formation and retrieval to the learning number \(\mathcal R=H/\Lambda\) for a representative snap-through network (\(N=80\), \(p_{\rm edge}=0.05\)). (a) Final memory content \(q_f\), the final value of Eq.~\eqref{eq:q}, as a function of \(\mathcal R\). The dashed red line indicates the threshold \(\mathcal R_c^{(q)}\), defined as the smallest value of the learning number for which the memory content exceeds \(10\%\) of the reference value measured at the baseline operating point \(\mathcal R_0=7.5\). (b) Mean recall coefficient \(\langle R\rangle\) as a function of \(\mathcal R\). The dashed red line indicates the functional threshold \(\mathcal R_c^{(R)}\), defined as the smallest value of \(\mathcal R\) for which \(\langle R\rangle \ge 0.9\). The dotted black line denotes the baseline parameter set \(\mathcal R_0=7.5\). Memory formation increases continuously with reinforcement, whereas the recall undergoes a rapid onset to near-unity similarity for small nonzero values of \(\mathcal R\). The plotted zero at \(\mathcal R=0\) denotes the absence of a learned memory; the cosine in Eq.~\eqref{eq:recall} is undefined for a zero memory vector. The figure indicates that activity-dependent reinforcement is required for memory formation, but that recall similarity becomes robust once a modest level of reinforcement is established. Beyond this point, increasing the learning number primarily affects memory content and robustness rather than retrieval accuracy itself.}
    \label{fig:app_fig_learningbound}
\end{figure}

Figure~\ref{fig:app_fig_learningbound} examines the onset of learning as the relative strength of reinforcement and forgetting is varied through the learning number \(\mathcal R=H/\Lambda\). The final memory content increases monotonically with \(\mathcal R\), indicating progressively stronger memory formation as reinforcement dominates forgetting. In contrast, the mean recall exhibits a rapid onset from a non-functional state at \(\mathcal R=0\) to near-unity retrieval for small non-zero values of \(\mathcal R\). This behaviour suggests that only a modest level of reinforcement is required to establish retrievable memory states, whereas increasing \(\mathcal R\) primarily strengthens and stabilizes the resulting memories. The baseline operating point used throughout the main text (\(\mathcal R_0=7.5\)) lies well within the robust-learning regime.

While Fig.~\ref{fig:app_fig_learningbound} identifies the onset of memory formation and reconstruction as the learning number is increased, it provides limited information regarding the stability of the resulting memory states. In particular, the rapid saturation of the recall coefficient suggests that memory retrieval becomes functional over a relatively broad range of learning numbers. To distinguish between memory formation and memory robustness, we therefore examine the response of the learned states to finite perturbations. The following analysis quantifies how the size of the attraction basin evolves with increasing reinforcement and determines whether larger values of \(\mathcal R\) improve recall accuracy or primarily increase the stability of the learned memories.

\section{Local robustness of learned memory states}\label{app:local_robustness}

To quantify the robustness of learned memories against finite perturbations, we define a characteristic basin radius \(\sigma_c\) as the perturbation amplitude at which the recall probability first falls below 0.5:
\begin{equation} \sigma_c = \min \left\{ \sigma : P_{\rm recall}(\sigma)<0.5 \right\}
\end{equation}

The parameter \(\sigma_c\) provides a simple measure of the size of the attraction basin associated with a learned state.

\begin{figure}[!htbp]
    \centering
    \includegraphics[width=1\linewidth]{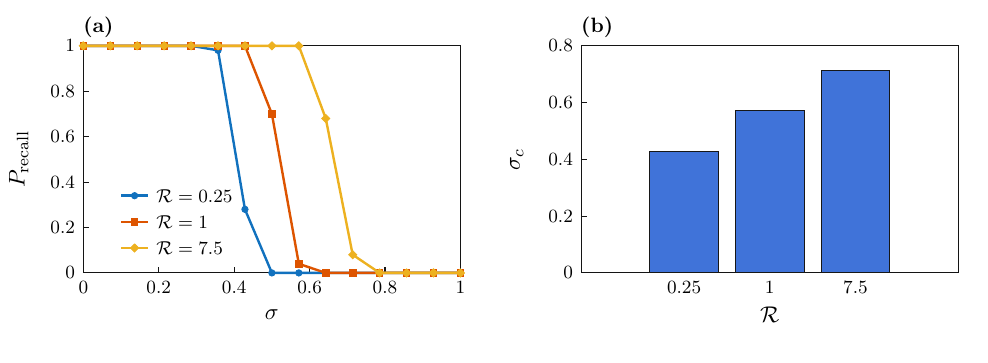}
    \caption{Local robustness of the learned memory states for different values of the learning number \(\mathcal R=H/\Lambda\). (a) Probability of successful memory recovery, \(P_{\rm recall}\), as a function of perturbation amplitude \(\sigma\). A trial is considered successful when the recovered memory exhibits a cosine similarity greater than 0.95 with the reference memory. For all investigated values of \(\mathcal R\), the recall remains close to unity for small perturbations and then decreases beyond a characteristic perturbation level. Increasing \(\mathcal R\) systematically shifts this decay toward larger perturbation amplitudes, indicating enhanced memory robustness. (b) Characteristic basin radius \(\sigma_c\), defined as the perturbation amplitude at which \(P_{\rm recall}\) first falls below 0.5. The basin radius grows monotonically with the learning number, showing that stronger reinforcement primarily enlarges the domain of attraction of the learned states. Together with Fig.~\ref{fig:app_fig_learningbound}, these results indicate that a modest level of reinforcement is sufficient to establish retrievable memories, whereas additional reinforcement mainly improves their robustness to perturbations.}
    \label{fig:app_fig_local_robust}
\end{figure}

Figure~\ref{fig:app_fig_local_robust} provides a geometric interpretation of the learning
boundary identified in Fig.~\ref{fig:app_fig_learningbound}.
Whereas Fig.~\ref{fig:app_fig_learningbound} demonstrates that only a modest level of
reinforcement is required to establish retrievable memories,
Fig.~\ref{fig:app_fig_local_robust} shows that increasing the learning number continues to
modify the stability of those memories.
For all investigated values of \(\mathcal R\), the recall probability
remains close to unity for sufficiently small perturbations and
decreases only beyond a characteristic perturbation amplitude.
Increasing the learning number shifts this decay toward larger
values of \(\sigma\), indicating that stronger reinforcement
increases the robustness of the learned states against finite
perturbations.

The characteristic basin radius \(\sigma_c\) grows monotonically
with \(\mathcal R\), demonstrating that reinforcement enlarges the domain of
attraction of the learned memories. These results suggest that
memory formation and memory stabilization occur on different scales.
A relatively small amount of reinforcement is sufficient to produce
retrievable memories, as shown by the rapid onset of recall in
Fig.~\ref{fig:app_fig_learningbound}, whereas larger reinforcement primarily increases the size
of their attraction basins. Consequently, increasing \(\mathcal R\) improves
the robustness of memory storage rather than the recall accuracy
itself, which is already close to unity once learning has been
established.

\section{Effective Memory Landscape} \label{app:effectivelandscape}
\begin{figure}[!htbp]
    \centering
    \includegraphics[width=1\linewidth]{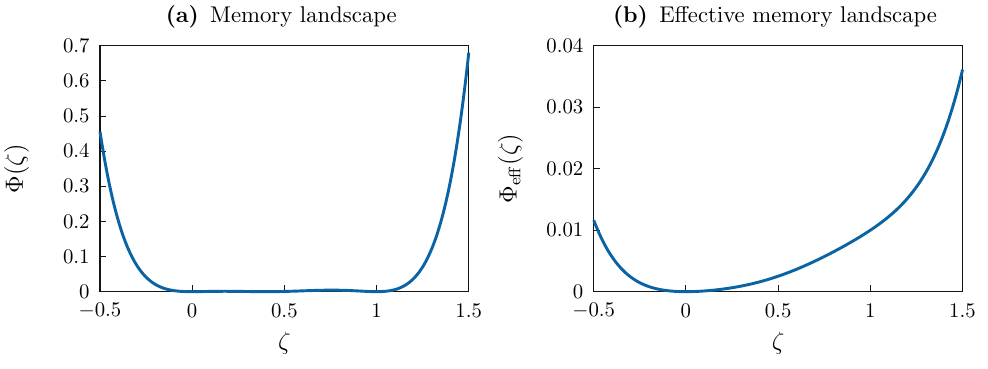}
    \caption{Memory and effective memory landscapes for the baseline parameter set used throughout the manuscript. (a) Dimensionless multistable memory potential \(\Phi(\zeta)\) [Eq.~\eqref{eq:memoryLandscape}], which possesses minima at \(\zeta=0\), \(\zeta=\rho_1\), and \(\zeta=1\). (b) Effective memory landscape \(\Phi_{\rm eff}(\zeta)\) [Eq.~\eqref{eq:effectiveMemoryLandscape}], obtained from the competition between landscape relaxation and forgetting. For the baseline parameters \(\Pi=0.02\), \(\Lambda=0.02\), and \(\rho_1=0.4\), the quadratic forgetting contribution strongly biases the dynamics toward the untrained state \(\zeta=0\), yielding a single dominant minimum of the effective landscape. This explains the decay observed during the forgetting stage of Fig.~\ref{fig:learnretainforget} and indicates that long-term memory retention depends on the balance between reinforcement and forgetting rather than on the memory landscape alone.}
    \label{fig:app_effmemorylandscapes}
\end{figure}

The forgetting dynamics provide additional insight into the multistable memory landscape introduced in Sec.~\ref{sec:dim-landscape}. Without reinforcement, Eq.~\eqref{eq:forgettingDynamics} is the gradient flow of the effective potential in Eq.~\eqref{eq:effectiveMemoryLandscape},
for which $\zeta' = - \frac{\partial \Phi_{\rm eff}} {\partial \zeta}$. Figure~\ref{fig:app_effmemorylandscapes} compares the original memory potential \(\Phi(\zeta)\) and the corresponding effective landscape \(\Phi_{\rm eff}(\zeta)\) for the baseline parameters used in the main text. While the original memory potential possesses multiple local minima associated with different memory levels, the additional quadratic contribution generated by the forgetting term strongly biases the dynamics toward the untrained state \(\zeta=0\). This observation has an important physical consequence. Within the baseline parameter regime, removal of reinforcement does not simply leave the memory variables trapped in a non-zero memory well. Instead, the forgetting term modifies the effective landscape and progressively drives the system toward the untrained configuration. Consequently, the decay observed during the forgetting stage of Fig.~\ref{fig:learnretainforget} is a direct consequence of the competition between landscape stabilization and memory loss. The effective landscape therefore clarifies the role of the memory variable in the present model. The multistable potential provides a set of preferred memory levels, whereas forgetting continuously biases the dynamics toward the untrained state. Persistent memory formation consequently depends on the balance between reinforcement and forgetting rather than on the landscape alone. The learned states observed in the main text should therefore be interpreted as dynamically maintained memory configurations arising from adaptive synaptic activity, rather than as permanent equilibrium states of the forgetting dynamics.

\section{Normalized Memory Separation} \label{app:normalizedmemoryseparation}

\begin{figure}[!htbp]
    \centering
    \includegraphics[width=1\linewidth]{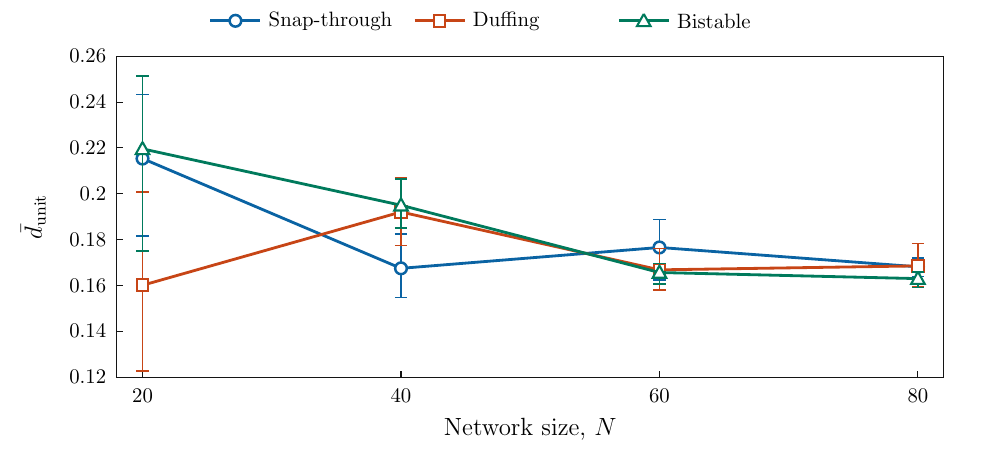}
    \caption{Mean normalized memory separation as a function of network size for snap-through, Duffing and bistable neurons. The normalized distance \(d_{ij}^{\rm unit}\) [Eq.~\eqref{eq:normalizeddistance}] depends only on the angular separation between memory states and is therefore independent of their overall magnitude. The reported quantity $\bar d_{\rm unit}=\frac{2}{M(M-1)}\sum_{i<j}d_{ij}^{\rm unit}$  measures the mean normalized separation between learned memories.
Error bars indicate 95\% bootstrap confidence intervals. In
contrast to the monotonic increase observed for the raw memory
distances and PCA separation in Figs.~\ref{fig:finistesizescaling} and~\ref{fig:memorymanifold}, the normalized
distance remains approximately constant across the investigated
range of network sizes. This result suggests that the growth of the
raw distances primarily reflects an expansion of the accessible
memory manifold rather than a substantial increase in the angular
separation between memory states. Memory organization therefore
remains strongly correlated even as the geometric extent of the
manifold increases.}
    \label{fig:app_normalizedistaceScaling_i1}
\end{figure}

The normalized-distance analysis shown in Fig.~\ref{fig:app_normalizedistaceScaling_i1} provides a
complementary perspective on the organization of the learned memory
states. Unlike the raw Euclidean distances and PCA separations
reported in the main text, the normalized distance \(d_{ij}^{\rm unit}\) in Eq.~\eqref{eq:normalizeddistance}
depends only on the angular separation between memory vectors and is
therefore insensitive to their overall magnitude.
The mean normalized separation remains approximately constant across
the investigated range of network sizes for all three neuron
potentials, with only modest fluctuations that remain within the
bootstrap confidence intervals. These results indicate that the
relative angular organization of the memory states changes little as
the network grows.

Consequently, the increase in the raw memory distances and PCA
separations reported in Figs.~\ref{fig:finistesizescaling} and~\ref{fig:memorymanifold} should be interpreted
primarily as an expansion of the accessible memory manifold rather
than as a substantial increase in the angular separation between
memories. The learned states therefore remain strongly correlated
even as the geometric extent of the memory manifold increases.
This observation is consistent with the overlap analyses presented
in the main text and further supports the interpretation that
adaptive mechanical networks organize memory through a correlated
memory structure whose characteristic scale grows with network size.

\begin{figure}[!htbp]
    \centering
    \includegraphics[width=1\linewidth]{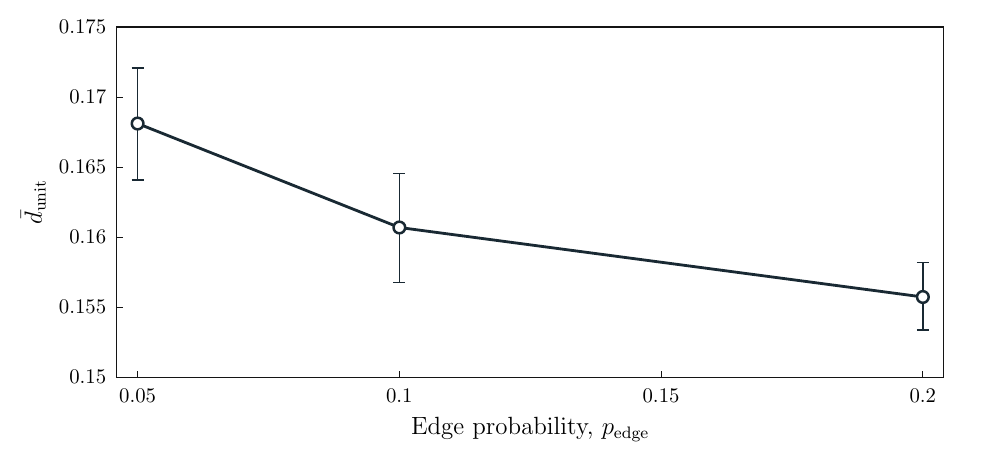}
    \caption{Mean normalized memory separation as a function of graph density for the reference network size \(N=80\) and snap-through neurons. The mean normalized separation \(\bar d_{\rm unit}\) is defined in the caption of Fig.~\ref{fig:app_normalizedistaceScaling_i1}.
Error bars correspond to 95\% bootstrap confidence intervals.
A modest decrease in \(\bar d_{\rm unit}\) is observed as the graph
density increases, indicating that denser networks produce slightly
more correlated memory states. Nevertheless, the overall variation
remains small, suggesting that the angular organization of the
memory states depends only weakly on network connectivity. Together
with the finite-size analyses presented in the main text, these
results indicate that adaptive learning primarily modifies the scale
of the memory manifold while largely preserving its underlying
geometric organization.}
    \label{fig:app_nomalizedseparation_i2}
\end{figure}

Figure~\ref{fig:app_nomalizedseparation_i2} examines the dependence of the normalized memory
separation on graph density for the reference network size
\(N=80\). The normalized distance exhibits only a weak dependence
on \(p_{\rm edge}\), with a slight decrease as the graph becomes
denser. This behaviour indicates that increasing connectivity does
not significantly increase the angular separation between memories.
Instead, memory states remain strongly correlated throughout the
investigated range of graph densities. Combined with the finite-size
and PCA analyses presented in the main text, these results suggest
that adaptive learning primarily modifies the scale of the memory
manifold rather than its underlying angular organization.

\clearpage
\bibliography{references}

@book{Hebb1949,
  author = {Hebb, Donald O.},
  title = {The Organization of Behavior: A Neuropsychological Theory},
  publisher = {Wiley},
  address = {New York},
  year = {1949},
}

@article{Tyssowski2023,
  author = {Ma, Huan and Khaled, Houda G. and Wang, Xiaohan and Mandelberg, Nataniel J. and Cohen, Samuel M. and He, Xingzhi and Tsien, Richard W.},
  title = {Excitation--Transcription Coupling, Neuronal Gene Expression and Synaptic Plasticity},
  journal = {Nature Reviews Neuroscience},
  volume = {24},
  number = {11},
  pages = {672--692},
  year = {2023},
  doi = {10.1038/s41583-023-00742-5},
}

@article{Chua1971,
  author = {Chua, Leon O.},
  title = {Memristor: The Missing Circuit Element},
  journal = {IEEE Transactions on Circuit Theory},
  volume = {18},
  number = {5},
  pages = {507--519},
  year = {1971},
  doi = {10.1109/TCT.1971.1083337},
}

@article{ChuaKang1976,
  author = {Chua, Leon O. and Kang, Sung Mo},
  title = {Memristive Devices and Systems},
  journal = {Proceedings of the IEEE},
  volume = {64},
  number = {2},
  pages = {209--223},
  year = {1976},
  doi = {10.1109/PROC.1976.10092},
}

@article{Pei2015,
  author = {Pei, Jin-Song and Wright, Joseph P. and Todd, Michael D. and Masri, Sami F. and Gay-Balmaz, Fran{\c{c}}ois},
  title = {Understanding Memristors and Memcapacitors in Engineering Mechanics Applications},
  journal = {Nonlinear Dynamics},
  volume = {80},
  number = {1--2},
  pages = {457--489},
  year = {2015},
  doi = {10.1007/s11071-014-1882-3},
}

@article{Stern2020,
  author = {Stern, Menachem and Pinson, Matthew B. and Murugan, Arvind},
  title = {Continual Learning of Multiple Memories in Mechanical Networks},
  journal = {Physical Review X},
  volume = {10},
  pages = {031044},
  year = {2020},
  doi = {10.1103/PhysRevX.10.031044},
}

@article{Satterthwaite2026,
  author = {Satterthwaite, Peter F. and Spector, Sarah O. and Conte, Maxwell and Hsieh, Teddy and Bobylev, Eduard O. and Venkatesh, Srinidhi and Johnson, Jeremiah A. and Niroui, Farnaz},
  title = {Viscoelastic Nanomechanical Devices for Neuromorphic Information Processing},
  journal = {Science Advances},
  volume = {12},
  number = {38},
  pages = {eaeg9893},
  year = {2026},
  doi = {10.1126/sciadv.aeg9893},
}

@article{Zhao2026,
  author = {Zhao, Fangchen and Chambers, Robert J. and Wang, Yang and Cai, Shengqiang},
  title = {Pneumatic Memristor Enabled by Elastic Multistabilities},
  journal = {Matter},
  volume = {9},
  pages = {102920},
  year = {2026},
  doi = {10.1016/j.matt.2026.102920},
}

@article{Riley2022,
  author = {Riley, Katherine S. and Koner, Subhadeep and Osorio, Juan C. and Yu, Yongchao and Morgan, Harith and Udani, Janav P. and Sarles, Stephen A. and Arrieta, Andres F.},
  title = {Neuromorphic Metamaterials for Mechanosensing and Perceptual Associative Learning},
  journal = {Advanced Intelligent Systems},
  volume = {4},
  number = {12},
  pages = {2200158},
  year = {2022},
  doi = {10.1002/aisy.202200158},
}

@article{Liu2023,
  author = {Liu, Zuolin and Fang, Hongbin and Xu, Jian and Wang, Kon-Well},
  title = {Cellular Automata Inspired Multistable Origami Metamaterials for Mechanical Learning},
  journal = {Advanced Science},
  volume = {10},
  number = {34},
  pages = {2305146},
  year = {2023},
  doi = {10.1002/advs.202305146},
}

@article{Hopfield1982,
  author = {Hopfield, John J.},
  title = {Neural Networks and Physical Systems with Emergent Collective Computational Abilities},
  journal = {Proceedings of the National Academy of Sciences},
  volume = {79},
  number = {8},
  pages = {2554--2558},
  year = {1982},
  doi = {10.1073/pnas.79.8.2554},
}

@article{Amit1985,
  author = {Amit, Daniel J. and Gutfreund, Hanoch and Sompolinsky, Haim},
  title = {Spin-Glass Models of Neural Networks},
  journal = {Physical Review A},
  volume = {32},
  number = {2},
  pages = {1007--1018},
  year = {1985},
  doi = {10.1103/PhysRevA.32.1007},
}

@book{Strogatz2018,
  author = {Strogatz, Steven H.},
  title = {Nonlinear Dynamics and Chaos: With Applications to Physics, Biology, Chemistry, and Engineering},
  edition = {Second},
  publisher = {CRC Press},
  address = {Boca Raton},
  year = {2018},
}

@book{Wiggins2003,
  author = {Wiggins, Stephen},
  title = {Introduction to Applied Nonlinear Dynamical Systems and Chaos},
  edition = {Second},
  publisher = {Springer},
  address = {New York},
  year = {2003},
  doi = {10.1007/b97481},
}

@article{Bilal2017,
  author = {Bilal, Osama R. and Foehr, Andr{\'e} and Daraio, Chiara},
  title = {Bistable Metamaterial for Switching and Cascading Elastic Vibrations},
  journal = {Proceedings of the National Academy of Sciences},
  volume = {114},
  number = {18},
  pages = {4603--4606},
  year = {2017},
  doi = {10.1073/pnas.1618314114},
}

@article{Erdos1959,
  author = {Erd{\H{o}}s, Paul and R{\'e}nyi, Alfr{\'e}d},
  title = {On Random Graphs {I}},
  journal = {Publicationes Mathematicae Debrecen},
  volume = {6},
  pages = {290--297},
  year = {1959},
  doi = {10.5486/PMD.1959.6.3-4.12},
}

@article{Gilbert1959,
  author = {Gilbert, Edgar N.},
  title = {Random Graphs},
  journal = {The Annals of Mathematical Statistics},
  volume = {30},
  number = {4},
  pages = {1141--1144},
  year = {1959},
  doi = {10.1214/aoms/1177706098},
}

@book{Jolliffe2002,
  author = {Jolliffe, Ian T.},
  title = {Principal Component Analysis},
  edition = {Second},
  publisher = {Springer},
  address = {New York},
  year = {2002},
  doi = {10.1007/b98835},
}

@article{ShampineReichelt1997,
  author = {Shampine, Lawrence F. and Reichelt, Mark W.},
  title = {The {MATLAB} {ODE} Suite},
  journal = {SIAM Journal on Scientific Computing},
  volume = {18},
  number = {1},
  pages = {1--22},
  year = {1997},
  doi = {10.1137/S1064827594276424},
}

\end{document}